\documentclass[11pt]{article}

\usepackage[a4paper, margin=0.85in]{geometry}
\usepackage{graphicx}

\usepackage{amsmath, amssymb, amsfonts, mathtools, bm, mathrsfs, ulem, amsthm} 
\usepackage{algorithm, algorithmic}

\usepackage{caption}
\usepackage{titlesec}
\usepackage{booktabs}

\usepackage{ascmac, enumitem}
\usepackage{csquotes, indentfirst}
\usepackage[affil-it]{authblk}
\usepackage{float, xcolor} 
\usepackage{subcaption}

\usepackage{hyperref}
\hypersetup{
    colorlinks=true, 
    citecolor=blue, 
    linkcolor=red, 
    urlcolor=orange, 
}

\renewcommand{\appendixname}{Appendix}
\newcommand{\startappendix}{
  \appendix

  \section*{\appendixname}
  \addcontentsline{toc}{section}{\appendixname}

  \titleformat{\section}[block]
  {\normalfont\large\bfseries}
  {\Alph{section}}{1em}{}

  \newtheorem{appendixthm}{Theorem}
  \renewcommand{\theappendixthm}{\arabic{appendixthm}}

  \newtheorem{appendixlem}{Lemma}
  \renewcommand{\theappendixlem}{\arabic{appendixlem}}

  \newtheorem{appendixcor}{Corollary}
  \renewcommand{\theappendixcor}{\arabic{appendixcor}}

  \let\thm\appendixthm
  \let\endthm\endappendixthm
  \let\lem\appendixlem
  \let\endlem\endappendixlem
  \let\cor\appendixcor
  \let\endcor\endappendixcor
}

\theoremstyle{definition}

\newtheorem{prop}{Proposition}[section]
\newtheorem{lem}{Lemma}[section]
\newtheorem{cor}{Corollary}[section]
\newtheorem{thm}{Theorem}[section]
\newtheorem{remark}{Remark}

\definecolor{orange}{rgb}{1.0, 0.647, 0.0}

\title{The $\gamma$-lasso for sparse precision matrix estimation: \\Existence and finite sample breakdown points}
\author[1]{Soma Nikai}
\author[1]{Shuhei Muroya}

\affil[1]{Joint Graduate School of Mathematics for Innovation, Kyushu University}

\date{}

\begin{document} 
\maketitle 

\begin{abstract}
The $\gamma$-lasso is a robust method for sparse precision matrix estimation under the Gaussian graphical model. 
Specifically, the $\gamma$-lasso is defined as an $M$-estimator obtained by modifying the main term of the graphical lasso objective function based on the minimization of the $\gamma$-divergence. 
In this paper, we investigate conditions for the existence of the $\gamma$-lasso and its breakdown point. 
Furthermore, we propose an $M$-estimator characterized as a minimizer of an objective function obtained by adding a penalty term that induces Ledoit--Wolf type shrinkage toward the identity matrix to the $\gamma$-lasso objective function. 
We establish conditions for the existence of the proposed estimator and evaluate its breakdown point. 
Through numerical experiments, we examine the behavior of the $\gamma$-lasso and the proposed estimator. 

\end{abstract}

\section{Introduction}
\subsection{Background}
Identifying pairs of variables that are conditionally independent given all remaining variables is a fundamental problem in multivariate analysis. 
One application is gene regulatory network analysis, where conditional independence characterizes the absence of direct associations between gene expression levels \cite{MKtB10}. 
Other applications include functional brain connectivity analysis \cite{HLS10} and modeling of dependence among financial assets \cite{MN17}. 

For a random vector following a multivariate Gaussian distribution, two variables are conditionally independent if and only if the corresponding off-diagonal entry of the precision matrix, which is the inverse of the covariance matrix, is zero \cite{E00}. 
Based on this equivalence, conditional independence among variables can be estimated by imposing sparsity on the off-diagonal entries of the precision matrix. 
A model for estimating conditional independence among variables under a multivariate Gaussian distribution is known as a Gaussian graphical model (GGM). 
Within this framework, we investigate methods for estimating both the conditional independence structure and the precision matrix, which is itself an important object of statistical estimation. 

A standard approach to sparse precision matrix estimation in GGMs is to minimize the sum of negative Gaussian log-likelihood and an $L^1$-penalty on the off-diagonal entries of the precision matrix \cite{YL07}. 
To estimate conditional independence among variables, it is sufficient to apply the $L^1$-penalty only to the off-diagonal entries of the precision matrix. 
On the other hand, the $L^1$-penalty is often applied to the diagonal entries as well to stabilize estimation or simplify mathematical expressions \cite{BGd08,C25,FD11,FHT08}. 
Following much of the existing literature, we refer to the estimator obtained by taking the negative Gaussian log-likelihood as the main term and imposing an $L^1$-penalty on the entire precision matrix, including its diagonal entries, as the graphical (G-) lasso \cite{FHT08}. 
To distinguish between the two estimators, we refer to the estimator that imposes an $L^1$-penalty only on the off-diagonal entries of the precision matrix as the off-diagonal graphical (ODG-) lasso. 

For the G-lasso and ODG-lasso, conditions for the existence \cite{BGd08,C25,LZ22} and uniqueness \cite{C25} of the estimators are known. 
Furthermore, under suitable high-dimensional asymptotic regimes, convergence rates for the precision matrix estimation error of the ODG-lasso \cite{RBLZ08} and model selection consistency in recovering the true conditional independence structure \cite{RWRY11} have been established. 
On the computational side, efficient algorithms have been proposed for solving the convex optimization problem associated with the G-lasso \cite{FHT08,MH12}. 
Owing to these theoretical and computational developments, the G-lasso and ODG-lasso have been widely used in various fields \cite{HLS10,MKtB10,MN17,SDS22}. 

However, because the G-lasso and ODG-lasso are based on Gaussian models, their estimates can be strongly affected by departures from normality, such as contamination by outliers. 
This sensitivity has been observed primarily through numerical experiments. 
Moreover, the additive finite sample breakdown point (AdBP) \cite{HR09, M76, MMYS17, T8614, TYN23} of the G-lasso is $1/(n+1)$, indicating that the G-lasso is also theoretically vulnerable to outliers in precision matrix estimation. 
Here, $n$ denotes the size of an i.i.d. sample drawn from the population distribution. 
The definition of the AdBP and details concerning the AdBP of the G-lasso are provided in Section~\ref{subsec:AdBP} and Section~\ref{subsec:glas}. 
Furthermore, these observations suggest that the adjacency matrix constructed from the estimated precision matrix is also susceptible to outliers. 

Various robust sparse precision matrix estimation methods based on the G-lasso and ODG-lasso have been developed. 
Existing robust sparse precision matrix estimation methods can be classified into three categories according to how robustness is achieved. 
The first approach is to modify the objective function. 
This approach includes methods based on modeling with a $t$-distribution \cite{FD11}, hard trimming of observations \cite{YL15}, and minimization of robust divergences \cite{HFS17,SL12}, such as the density power divergence \cite{BHHJ98}. 
The second approach is to use semiparametric methods based on copulas, including Gaussian copulas, to relax the Gaussian distributional assumption and estimate latent correlation structures through marginal transformations or rank-based measures such as Kendall's rank correlation coefficient \cite{B14,LHYLW12,LLW09}. 
The third approach is to address cell-wise contamination, in which only some components of each observation are contaminated, through a two-stage procedure that robustly estimates the individual entries of the correlation matrix and then uses the resulting matrix as input to the G-lasso \cite{AM22,KFD18,LT18,OC15,TMW16}. 

In this paper, we focus on the $\gamma$-lasso \cite{HFS17}. 
The $\gamma$-lasso is an $M$-estimator that robustifies the ODG-lasso by replacing the negative Gaussian log-likelihood with a loss based on the $\gamma$-divergence \cite{FE08}. 
In \cite{HFS17}, extensive numerical comparisons were conducted with point estimators of the precision matrix based on the dp-lasso \cite{SL12}, $t$-lasso \cite{FD11}, nonparanormal \cite{LLW09}, skeptic \cite{LHYLW12}, and ROCKET \cite{BK18}, demonstrating the good estimation performance of the $\gamma$-lasso, particularly when the contamination proportion is large or the contamination is asymmetric. 
The $\gamma$-lasso has also been applied to metabolic brain connectivity estimation \cite{VSCB21}. 
Related methods have been developed for Bayesian graphical modeling \cite{OH25} and time-dependent precision matrix estimation \cite{SBV22}. 

From a theoretical perspective, the $\gamma$-lasso has been shown to possess the redescending property, whereby the contribution of an observation to the estimating equations converges to zero as the norm of the observation tends to infinity \cite{HFS17}. 
While this redescending property suggests strong robustness against extreme outliers, it does not directly address whether the estimator itself breaks down when a finite number of observations are added. 
Different robustness measures capture distinct aspects of an estimator's robustness \cite{HR09}. 
In particular, an analysis of the breakdown point can provide insights into the configurations of contaminating observations to which the estimator is vulnerable \cite{NGT26,T8614}. 
The breakdown points of sparse precision matrix estimators have been studied for two-stage estimation methods that employ robust covariance matrix estimators \cite{OC15}. 
On the other hand, theoretical investigations of breakdown points remain limited for $L^1$-penalized $M$-estimators of sparse precision matrices that directly robustify the objective function, such as the $\gamma$-lasso. 

To investigate the breakdown point of an estimator, it is necessary to establish conditions for its existence. 
For $M$-estimation of covariance matrices and scatter matrices in elliptical distributions, conditions for the existence of estimators have been extensively studied, both in unpenalized settings \cite{KT91,M76,PCQ14,T88} and in penalized settings \cite{NGT26,OT14,SBP14,W12a,YT26,ZWG13}. 
However, the objective function of the $\gamma$-lasso differs from those considered for the classes of estimators studied in the existing literature, and thus the existing results cannot be directly applied. 

\subsection{Main contributions}
This paper analyzes the existence of the $\gamma$-lasso estimator in finite sample settings and evaluates its robustness in terms of the AdBP. 
First, for both the known-mean and unknown-mean cases, we establish conditions under which the $\gamma$-lasso objective function proposed in \cite{HFS17} attains its minimum. 
Second, based on the resulting existence conditions, we determine the AdBP of the $\gamma$-lasso when the mean is known. 
Third, based on the insights obtained from these analyses, we propose a new $M$-estimator by adding to the $\gamma$-lasso objective function a penalty term \cite{W08} that induces Ledoit--Wolf (LW-) type shrinkage toward the identity matrix \cite{LW04}.
For the proposed estimator, we establish conditions for its existence and boundedness and evaluate its AdBP in both the known-mean and unknown-mean cases. 

Among the results obtained in this paper, we highlight the following two findings. 
First, we show that the $\gamma$-lasso has an AdBP of $1/(n+1)$ when the mean is known, despite possessing the redescending property. 
Second, we show that the proposed estimator has an AdBP of $1$ when the mean is known.  
The former provides a concrete demonstration that the redescending property and the breakdown point capture different aspects of estimator robustness.  
The latter implies that the proposed estimator does not break down even when an arbitrary finite number of observations are added, demonstrating that the proposed penalty term contributes to improved robustness against additive contamination. 

\subsection{Organization and notation}
This paper is organized as follows.
In Section~\ref{sec:pre}, we formulate the estimation problem and review the existing estimators and the definition of the AdBP.
In Section~\ref{sec:mk}, we establish conditions for the existence of global minimizers of the $\gamma$-lasso and the proposed estimator and evaluate their AdBPs when the mean is known.
In Section~\ref{sec:muk}, we investigate the existence of global minimizers of both objective functions and evaluate the AdBP of the proposed estimator when the mean is unknown. 
In Section~\ref{sec:numex}, we examine the effect of the proposed penalty term on estimation performance through numerical experiments. 
In Section~\ref{sec:proof}, we provide proofs of the theoretical results.
Finally, in Section~\ref{sec:sum}, we summarize the main findings and discuss directions for future research. 
Technical details are provided in the appendix. 

For $k \in \mathbb{N}$, let $[k] \coloneqq \{1,\ldots,k\}$ and $\mathbb{N}_0 \coloneqq \{0\} \cup \mathbb{N}$. 
For $x \in \mathbb{R}$, define the ceiling and floor functions by $\lceil x \rceil \coloneqq \min\{k \in \mathbb{Z}: k \ge x\}$ and $\lfloor x \rfloor \coloneqq \max\{k \in \mathbb{Z}: k \le x\}$, respectively. 
Let $\mathcal{S}^p$, $\mathcal{S}_{+}^p$, and $\mathcal{S}_{++}^p$
denote the sets of $p \times p$ real symmetric, symmetric positive
semidefinite, and symmetric positive definite matrices, respectively. 
Let $I_p$ and $0_{p \times p}$ denote the $p \times p$
identity and zero matrices, respectively. 
Let $\bm{1}_p$ and $\bm{e}_j$ denote the vector of ones and the $j$-th standard basis vector in $\mathbb{R}^p$, respectively. 
For $\bm{a}=(a_1,\ldots,a_p)^\top \in \mathbb{R}^p$ and $A=(A_{jk}) \in \mathbb{R}^{p \times p}$, let $\operatorname{diag}(\bm{a})$ and $\operatorname{diag}(A)$ denote the diagonal matrices with diagonal entries $a_1,\ldots,a_p$ and $A_{11},\ldots,A_{pp}$, respectively. 
For $A \in \mathbb{R}^{p \times p}$, let $\|A\|_1 \coloneqq \sum_{j,k=1}^p |A_{jk}|$ and $\|A\|_\mathrm{F} \coloneqq \sqrt{\operatorname{Tr}[AA^\top]}$. 
For $A \in \mathcal{S}^p$, let $\lambda_1(A) \ge \cdots \ge \lambda_p(A)$ denote its eigenvalues, counted with multiplicity, and let $\bm{\gamma}_1(A), \ldots, \bm{\gamma}_p(A)$ be a corresponding orthonormal eigenvectors. 
For $A,B \in \mathcal{S}^p$, write $A \preceq B$
if $B-A \in \mathcal{S}_+^p$. 
For $\bm{x} \in \mathbb{R}^p$, let $\|\bm{x}\|_2$ denote the Euclidean norm of $\bm{x}$. 
Let $\mathcal{N}_p(\bm{\mu},\Sigma)$ denote the $p$-dimensional Gaussian distribution with mean vector $\bm{\mu}$ and covariance matrix $\Sigma$. 

\section{Preliminaries}\label{sec:pre}
\subsection{Gaussian graphical model}\label{subsec:ggm}
Let $p \ge 3$, $\bm{\mu} \in \mathbb{R}^p$, and $\Omega \in \mathcal{S}_{++}^p$, and suppose that $\bm{X} = (X_1, X_2, \ldots, X_p)^\top \sim \mathcal{N}_p(\bm{\mu}, \Omega^{-1})$. 
For distinct $j,k \in [p]$, we define
\[
    \bm{X}_{-(j, k)} \coloneq (X_\ell)_{\ell \in [p] \setminus \{j,k\}}^\top \text{. }
\] 
The notation $X_j \perp\!\!\!\perp X_k \mid \bm{X}_{-(j, k)}$ indicates that $X_j$ and $X_k$ are conditionally independent given $\bm{X}_{-(j,k)}$. 
For any distinct $j,k \in [p]$,
\begin{equation}\label{eq:GGM}
    X_j \perp\!\!\!\perp X_k \mid \bm{X}_{-(j, k)} \quad \Longleftrightarrow \quad \Omega_{jk} = 0 \text{. }
\end{equation}

The presence or absence of conditional independence between variables is often represented by the absence or presence of edges in a graph whose nodes represent the variables. 
A Gaussian model for estimating conditional independence relationships based on \eqref{eq:GGM} is referred to as a GGM. 

\subsection{Formulation of the problem}
Throughout this paper, let $p \ge 3$, and consider an i.i.d. sample $\bm{X}_1, \ldots, \bm{X}_n$ of size $n$ drawn from a distribution on $\mathbb{R}^p$ with finite second moments. 
Denote realized values of $\bm{X}_1,\ldots, \bm{X}_n$ by $\bm{x}_1, \ldots, \bm{x}_n \in \mathbb{R}^p$. 
We assume that the covariance matrix of the underlying distribution is positive definite, and denote the precision matrix by $\Omega \in \mathcal{S}_{++}^p$. 
In certain settings, we assume that the underlying distribution is $\mathcal{N}_p(\bm{\mu}, \Omega^{-1})$. 
We equip $\mathbb{R}^p$ and $\mathcal{S}^p$ with their Euclidean topologies. 
No restriction is imposed on the relative magnitudes of $n$ and $p$. 

When the population mean $\bm{\mu}$ is unknown, we consider the problem of estimating both $\bm{\mu}$ and $\Omega \in \mathcal{S}_{++}^p$ from $(\bm{x}_1, \ldots, \bm{x}_n)$. 
In this case, we write $\Theta \coloneq \mathbb{R}^p \times \mathcal{S}_{++}^p$. 
When $\bm{\mu}$ is known, we set $\bm{\mu} = \bm{0}$ without loss of generality. 

\subsection{Additive finite sample breakdown point}\label{subsec:AdBP}
The breakdown point provides a measure of an estimator's robustness to data contamination. 
In the finite sample setting, breakdown points can be defined in terms of either replacement contamination or additive contamination. 
In this paper, we consider the additive finite sample breakdown point (AdBP), which evaluates the effect of adding arbitrary observations to a fixed dataset. 

Let $\mathrm{X}=(\bm{x}_1,\ldots,\bm{x}_n)$ be a dataset of $n$ observations, and let $\mathrm{Y}=(\bm{y}_1,\ldots,\bm{y}_m)$ denote $m$ arbitrary contaminating observations. 
Define the contaminated dataset by
\[
    \mathrm{Z}
    \coloneqq
    (\bm{x}_1,\ldots,\bm{x}_n,\bm{y}_1,\ldots,\bm{y}_m)
    =
    (\bm{z}_1,\ldots,\bm{z}_N),
    \qquad N\coloneqq n+m.
\]
The contamination proportion is then defined as
\[
    \varepsilon_m \coloneqq \frac{m}{N}.
\]

Let $\hat{\xi}(\cdot)$ denote a fixed estimation procedure for $\xi \in \Xi$, and let $\hat{\xi}(\mathrm{W})$ denote the resulting estimate based on the dataset $\mathrm{W}$, whenever it exists. 
We assume that $\hat{\xi}(\mathrm{X})$ is well-defined and belongs to $\Xi$. 
To measure the effect of contamination, we introduce a discrepancy function $B: \Xi^2 \to [0,\infty)$, whose required properties will be specified below. 
When an estimator is defined through global minimization and the global minimizer exists but is not unique, $\hat{\xi}(\cdot)$ denotes an arbitrary but fixed single-valued selection from the set of global minimizers. 

For fixed $\mathrm{X}$, define
\[
\begin{aligned}
    \mathcal{A}_m(\mathrm{X}) &\coloneq \{ \mathrm{Z} = (\bm{x}_1,\ldots,\bm{x}_n,\bm{y}_1,\ldots,\bm{y}_m) : \, \bm{y}_1, \ldots, \bm{y}_m \in \mathbb{R}^p\}, \\
    \mathcal{E}_m(\mathrm{X}) &\coloneq \{ \mathrm{Z} \in \mathcal{A}_m(\mathrm{X}) : \, \hat{\xi}(\mathrm{Z}) \textnormal{ exists in } \Xi\}, 
\end{aligned}
\] 
and
\[
    b \left(\varepsilon_m ; \, \hat{\xi}(\cdot), \mathrm{X} \right) \coloneqq
    \left\{
      \begin{array}{ll}
      \displaystyle \sup_{\mathrm{Z} \in \mathcal{A}_m(\mathrm{X})} B \left(\hat{\xi} (\mathrm{X}), \hat{\xi}(\mathrm{Z}) \right) & \quad (\mathcal{E}_m(\mathrm{X}) = \mathcal{A}_m(\mathrm{X}) ) \text{, } \\
      \infty & \quad (\mathcal{E}_m(\mathrm{X}) \neq \mathcal{A}_m(\mathrm{X})) \text{. }
    \end{array}
    \right.
\]
We say that $\hat{\xi}(\cdot)$ breaks down with respect to $\mathrm{X}$ at $\varepsilon_m$ if $b \left(\varepsilon_m ; \, \hat{\xi}(\cdot), \mathrm{X} \right) = \infty$. 
The AdBP of the estimator $\hat{\xi}(\cdot)$ is defined by 
\[
    \varepsilon^* \left( \hat{\xi}(\cdot), \mathrm{X} \right) \coloneqq \min \left( \left\{ \varepsilon_m : \, b \left(\varepsilon_m ; \, \hat{\xi}(\cdot), \mathrm{X} \right) = \infty \right\} \cup \{1\} \right)\text{. }
\]

For the estimation of $\Omega \in \mathcal{S}_{++}^p$, we consider a continuous discrepancy function $B_1(\cdot, \cdot)$ that satisfies
\[
    B_1 \left( \Omega_1, \Omega_2 \right) \to \infty \quad \text{as} \quad \lambda_p(\Omega_2) \to 0 \ \text{or}\ \lambda_1(\Omega_2) \to \infty \text{. }
\]
For the estimation of $\bm{\mu} \in \mathbb{R}^p$, we consider a continuous discrepancy function $B_2(\cdot, \cdot)$ that satisfies
\[
    B_2 \left( \bm{\mu}_1, \bm{\mu}_2 \right) \to \infty \quad \text{as} \quad \| \bm{\mu}_2 \|_2 \to \infty \text{. }
\]
Examples of such discrepancy functions are $B_1 \left( \Omega_1, \Omega_2 \right) = \operatorname{Tr}[\Omega_1 \Omega_2^{-1} + \Omega_1^{-1} \Omega_2]$ \cite{T8614, TYN23} and $B_2 \left( \bm{\mu}_1, \bm{\mu}_2 \right) = \|\bm{\mu}_1 - \bm{\mu}_2\|$. 
For the joint estimation of $(\bm{\mu}, \Omega) \in \Theta$, we define
\[
    B_3 \left( (\bm{\mu}_1, \Omega_1), (\bm{\mu}_2, \Omega_2) \right) \coloneq B_1 \left( \Omega_1, \Omega_2 \right) + B_2 \left( \bm{\mu}_1, \bm{\mu}_2 \right) \text{. }
\]

\subsection{G-lasso}\label{subsec:glas}
\subsubsection{Definition of the G-lasso}
Based on \eqref{eq:GGM}, we aim to obtain a sparse estimate of the off-diagonal entries of $\Omega$. 
We consider the optimization problem
\begin{equation}\label{op:odglas}
    \inf_{\Omega \in \mathcal{S}_{++}^p} \left\{ \operatorname{Tr}\left[\Omega S\right] - \log|\Omega| + \frac{\alpha_1}{2} \left\| \Omega-\operatorname{diag}(\Omega) \right\|_1 \right\}
\end{equation}
which is obtained by adding an $L^1$-penalty term to the objective function for maximum likelihood estimation of $\Omega \in \mathcal{S}_{++}^p$ \cite{YL07}. 
Here, $S \in \mathcal{S}_{+}^p$ denotes the sample covariance matrix defined by
\[
    S \coloneq \frac{1}{n} \sum_{i=1}^n (\bm{x}_i-\bar{\bm{x}})(\bm{x}_i-\bar{\bm{x}})^\top,
    \qquad
    \bar{\bm{x}} \coloneq \frac{1}{n} \sum_{i=1}^n \bm{x}_i,
\]
and $\alpha_1 \in [0,\infty)$ is a penalty parameter. 

Since the conditional independence structure is determined by
the off-diagonal entries of $\Omega$, it is sufficient to apply an $L^1$-penalty only to the off-diagonal entries. 
On the other hand, to stabilize estimation and simplify the mathematical formulation, it is also common to apply an $L^1$-penalty to the diagonal entries of $\Omega$ \cite{BGd08,C25,FD11,FHT08}. 
In this case, we consider the optimization problem
\begin{equation}\label{op:glas}
    \min_{\Omega \in \mathcal{S}_{++}^p} 
    \left\{ \operatorname{Tr}\left[\Omega S\right] - \log|\Omega| + \frac{\alpha_1}{2} \left\| \Omega \right\|_1 \right\}\text{. }
\end{equation}
Throughout this paper, we refer to the $M$-estimator characterized by the optimization problem~\eqref{op:glas} simply as the graphical (G-) lasso. 

Furthermore, for $\alpha_1, \alpha_2 \in [0, \infty)$, we define
\[
    P_{\alpha_1, \alpha_2}(\Omega) \coloneq \frac{\alpha_1}{2} \left\| \Omega-\operatorname{diag}(\Omega) \right\|_1 + \frac{\alpha_2}{2} \operatorname{Tr}[\Omega] \qquad (\Omega \in \mathcal{S}_{++}^p)
\]
and consider the optimization problem
\begin{equation} \label{op:glas2}
    \inf_{\Omega \in \mathcal{S}_{++}^p} 
    \left\{ \operatorname{Tr}\left[\Omega S\right] - \log|\Omega| + P_{\alpha_1, \alpha_2}(\Omega) \right\} \text{, }
\end{equation}
thereby explicitly distinguishing between the penalties imposed on the off-diagonal and diagonal entries of $\Omega$. 
Here, $\alpha_2 \in [0, \infty)$ is also a penalty parameter. 
Note that the case $\alpha_1 = \alpha_2$ corresponds to the G-lasso. 

A representative algorithm for finding a global minimizer of the optimization problem~\eqref{op:glas} is the graphical lasso, which takes $S$ as input and is based on block coordinate descent \cite{FHT08}. 
Here, the objective function in \eqref{op:glas2} can be rewritten as
\[
    \operatorname{Tr}\left[\Omega S\right] - \log|\Omega| + P_{\alpha_1, \alpha_2}(\Omega) = \operatorname{Tr}\left[\Omega \left(S + \frac{\alpha_2 - \alpha_1}{2} I_p \right) \right] - \log|\Omega|+ \frac{\alpha_1}{2} \left\| \Omega \right\|_1 \text{.}
\]
Therefore, a global minimizer of \eqref{op:glas2} can be obtained by applying block coordinate descent to \eqref{op:glas} with $S$ replaced by $S + \{(\alpha_2 - \alpha_1)/2\} I_p$. 
Moreover, the penalty term involving $\operatorname{Tr}[\Omega]$ induces ridge-type shrinkage analogous to the covariance adjustment $S + \alpha I_p$, which is related to the LW shrinkage approach \cite{LW04,OT14,PCQ14,SBP14,W08}. 

\subsubsection{AdBP of the G-lasso}
The stationarity condition for the G-lasso is that there exists a matrix $T(\Omega) \in \mathcal{S}^p$ satisfying
\[ 
\begin{aligned} 
    T(\Omega)_{jj} &= 1 \text{ for all } j \in [p] \text{, } \\ 
    T(\Omega)_{jk} &\in \left\{ \begin{array}{ll} \displaystyle \{\operatorname{sign}(\Omega_{jk})\} & \quad (\Omega_{jk} \neq 0), \\ {[-1, 1]} & \quad (\Omega_{jk} = 0), \end{array} \right. \text{ for all } (j, k) \in [p]^2 \text{ with } j \neq k 
\end{aligned} 
\] 
such that
\begin{equation}\label{eq:gl_tc}
    S - \Omega^{-1} + \frac{\alpha_1}{2} T(\Omega) = 0_{p \times p} \text{. }
\end{equation}

For any $t \in (0,\infty)$, define $\mathrm{Z}_t^1 \coloneq (\bm{x}_1, \ldots, \bm{x}_n, t \bm{e}_1)$, and let $S_t^1$ denote the sample covariance matrix computed from $\mathrm{Z}_t^1$. 
Then, applying \eqref{eq:gl_tc} to $\mathrm{Z}_t^1$, we obtain
\[
    \left(\hat{\Omega} \left(\mathrm{Z}_t^1 \right)^{-1} \right)_{11} = (S_t^1)_{11} + \frac{\alpha_1}{2} \to \infty \qquad (t \to \infty) \text{, }
\]
which yields $\varepsilon^* \left( \hat{\Omega}(\cdot), \mathrm{X} \right) = 1 / (n+1)$. 

\subsection[gamma-lasso and its extension]{$\gamma$-lasso and its extension}
\subsubsection[Definition of the gamma-lasso]{Definition of the $\gamma$-lasso}
An $M$-estimator of $(\bm{\mu}, \Omega)$ based on the minimization of the $\gamma$-divergence \cite{FE08} was proposed in \cite{HFS17} and is characterized by the optimization problem
\begin{equation}\label{op:gamlas}
    \inf_{(\bm{\mu}, \Omega) \in \Theta} 
    \left\{ -\frac{1}{\gamma} \log\left( \frac{1}{n}\sum_{i=1}^{n} \exp \left( -\frac{\gamma}{2} (\bm{x}_i - \bm{\mu})^\top \Omega (\bm{x}_i - \bm{\mu}) \right) \right) - \frac{1}{2(1+\gamma)}\log|\Omega| + P_{\alpha_1, 0} (\Omega) \right\} \text{. }
\end{equation} 
Here, $\alpha_1 \in [0, \infty)$ is a penalty parameter, and $\gamma \in (0,\infty)$ is a parameter arising from the $\gamma$-divergence that controls the robustness of estimation. 

In particular, as $\gamma \downarrow 0$, the objective function in~\eqref{op:gamlas} converges pointwise to the objective function in~\eqref{op:odglas}. 
Throughout this paper, we refer to the $M$-estimator characterized by the optimization problem~\eqref{op:gamlas} as the $\gamma$-lasso. 

In what follows, we define
\[
    \begin{aligned}
        L_{\alpha_1, \alpha_2}^\gamma(\bm{\mu}, \Omega ; \mathrm{X}) \coloneq -\frac{1}{\gamma} \log\left( \frac{1}{n}\sum_{i=1}^{n} \exp \left( -\frac{\gamma}{2}
(\bm{x}_i - \bm{\mu})^\top \Omega (\bm{x}_i - \bm{\mu}) \right) \right) - \frac{1}{2(1+\gamma)}\log|\Omega| + P_{\alpha_1, \alpha_2}(\Omega) \\ \quad \left( (\bm{\mu}, \Omega) \in \Theta \right) \text{. }
    \end{aligned}
\]
Following the discussion in Section~\ref{subsec:glas}, we consider the optimization problem
\begin{equation}\label{op:gamlas2}
    \inf_{(\bm{\mu}, \Omega) \in \Theta} 
    \left\{ L_{\alpha_1, \alpha_2}^\gamma(\bm{\mu}, \Omega ; \mathrm{X}) \right\} \text{. }
\end{equation}
When there is no risk of confusion, we simply write $L_{\alpha_1, \alpha_2}^\gamma(\bm{\mu}, \Omega)$ instead of $L_{\alpha_1, \alpha_2}^\gamma(\bm{\mu}, \Omega ; \mathrm{X})$. 
The case $\alpha_2 = 0$ corresponds to the original $\gamma$-lasso, whereas the case $\alpha_2 > 0$ corresponds to our proposed estimator. 

\subsubsection[MM updates]{MM updates}\label{subsec:MM}
A majorization--minimization (MM) algorithm for computing $\gamma$-lasso estimates was proposed \cite{HFS17}, in which Jensen's inequality is used to construct a majorizing function for the objective function in~\eqref{op:gamlas}. 
We show that the same approach can be applied to the proposed estimator with $\alpha_2 \in (0,\infty)$. 

We define
\[
    \begin{aligned}
        u_\gamma(s) &\coloneq \exp \left( -\frac{\gamma}{2}s \right) \quad (s \in [0, \infty)), \\
        w_i (\bm{\mu}, \Omega) &\coloneq \frac{u_\gamma((\bm{x}_i - \bm{\mu})^\top \Omega (\bm{x}_i - \bm{\mu}))}{\sum_{i' = 1}^n  u_\gamma((\bm{x}_{i'} - \bm{\mu})^\top \Omega (\bm{x}_{i'} - \bm{\mu}))} \quad ((\bm{\mu}, \Omega) \in \Theta) \text{. }
    \end{aligned}
\]
Then, for any $(\bm{\mu}, \Omega) \in \Theta$ and any fixed $(\bm{\mu}^{(k)}, \Omega^{(k)}) \in \Theta$, Jensen's inequality yields
\begin{equation*}
\begin{split}
&-\frac{1}{\gamma} \log\!\left( \frac{1}{n}\sum_{i=1}^{n}
    \exp\!\left( -\frac{\gamma}{2} (\bm{x}_i - \bm{\mu})^\top
    \Omega (\bm{x}_i - \bm{\mu}) \right) \right) \\
&\quad \le \frac{1}{2} \operatorname{Tr}\!\left[ \Omega \left\{ \sum_{i=1}^{n}
    w_i(\bm{\mu}^{(k)}, \Omega^{(k)}) (\bm{x}_i - \bm{\mu})
    (\bm{x}_i - \bm{\mu})^\top \right\} \right]
    + C(\bm{\mu}^{(k)}, \Omega^{(k)}) \text{, }
\end{split}
\end{equation*}
where $C(\bm{\mu}^{(k)}, \Omega^{(k)})$ is a constant independent of $(\bm{\mu}, \Omega)$. 
For the remainder of this section, we occasionally use the notation
\[
    \theta \coloneq (\bm{\mu}, \Omega), \qquad \theta^{(k)} \coloneq (\bm{\mu}^{(k)}, \Omega^{(k)}) 
\]
for simplicity.
We define the functions $\tilde{Q}_{\alpha_1, \alpha_2}(\cdot, \cdot), Q_{\alpha_1, \alpha_2}(\cdot, \cdot): \Theta \times \Theta \to \mathbb{R}$ by
\[
    \begin{aligned}
        \tilde{Q}_{\alpha_1, \alpha_2}(\theta, \theta^{(k)}) &\coloneq \frac{1}{2} \operatorname{Tr} \left[ \Omega \, \left\{ \sum_{i=1}^{n} w_i(\bm{\mu}^{(k)}, \Omega^{(k)}) (\bm{x}_i - \bm{\mu}) (\bm{x}_i - \bm{\mu})^\top \right\}  \right] - \frac{1}{2(1+\gamma)}\log|\Omega| + P_{\alpha_1, \alpha_2}(\Omega) \text{, }\\
        Q_{\alpha_1, \alpha_2}(\theta, \theta^{(k)}) &\coloneq \tilde{Q}_{\alpha_1, \alpha_2}(\theta, \theta^{(k)}) + C(\theta^{(k)}) \text{. }
    \end{aligned}
\]

Here, for fixed $\Omega$, we have
\[
    \left\{ \sum_{i=1}^n w_i (\bm{\mu}^{(k)}, \Omega^{(k)}) \bm{x}_i \right\} = \operatorname*{arg\,min}_{\bm{\mu} \in \mathbb{R}^p} \tilde{Q}_{\alpha_1, \alpha_2}((\bm{\mu}, \Omega), (\bm{\mu}^{(k)}, \Omega^{(k)})) \text{. }
\]
Starting from an initial value $\theta^{(0)} \in \Theta$, we update the sequence $\{\theta^{(k)} \}_{k \in \mathbb{N}_0}$ according to
\[
    \begin{aligned}
        \bm{\mu}^{(k+1)} &\gets \sum_{i=1}^n w_i (\bm{\mu}^{(k)}, \Omega^{(k)}) \bm{x}_i \text{, }\\
        \Omega^{(k+1)} &\gets \operatorname*{arg\,min}_{\Omega \in \mathcal{S}_{++}^p} \tilde{Q}_{\alpha_1, \alpha_2}((\bm{\mu}^{(k+1)}, \Omega), (\bm{\mu}^{(k)}, \Omega^{(k)})) \text{. }
    \end{aligned}
\]
The optimization problem
\[
    \min_{\Omega \in \mathcal{S}_{++}^p} \tilde{Q}_{\alpha_1, \alpha_2}((\bm{\mu}^{(k+1)}, \Omega), (\bm{\mu}^{(k)}, \Omega^{(k)}))
\]
can be solved to obtain a unique global minimizer by block coordinate descent or related methods, by replacing $S$ in \eqref{op:odglas} with
\[
    (1+\gamma) \left\{ \sum_{i=1}^n w_i(\bm{\mu}^{(k)}, \Omega^{(k)}) (\bm{x}_i - \bm{\mu}^{(k+1)}) (\bm{x}_i - \bm{\mu}^{(k+1)})^\top + \alpha_2 I_p \right\}
\]
and replacing $\alpha_1$ with $2(1+\gamma)\alpha_1$.

The sequence $\left\{L_{\alpha_1, \alpha_2}^\gamma(\bm{\mu}^{(k)}, \Omega^{(k)})\right\}_{k \in \mathbb{N}_0}$ is monotonically non-increasing \cite{HFS17}. 
Furthermore, by Proposition~1 and Theorem~1 of~\cite{RHL13}, every accumulation point of $\left\{ (\bm{\mu}^{(k)}, \Omega^{(k)} )\right\}_{k \in \mathbb{N}_0}$ is a stationary point of $L_{\alpha_1,\alpha_2}^\gamma(\cdot,\cdot)$. 

A similar MM algorithm can also be constructed for estimating only $\Omega$ when the population mean $\bm{\mu}$ is known and set to $\bm{0} \in \mathbb{R}^p$ without loss of generality. 

\subsubsection[Equivariance and invariance]{Equivariance and invariance}
Let $\mathrm{X}=(\bm{x}_1,\ldots,\bm{x}_n)\in(\mathbb{R}^p)^n$. 
For any $p\times p$ nonsingular matrix $A$ and any $\bm{b}\in\mathbb{R}^p$, let $A\mathrm{X}+\bm{b}$ denote the dataset obtained by applying the affine transformation
$\bm{x}_i\mapsto A\bm{x}_i+\bm{b}$ for $i\in[n]$. 
A location estimator $\hat{\bm{\mu}}(\cdot)$ is said to be translation equivariant if, for any $\bm{b}\in\mathbb{R}^p$, the relation
\[
    \hat{\bm{\mu}}(\mathrm{X}+\bm{b}) = \hat{\bm{\mu}}(\mathrm{X})+\bm{b}
\]
holds whenever $\hat{\bm{\mu}}(\mathrm{X})$ and $\hat{\bm{\mu}}(\mathrm{X}+\bm{b})$ exist. 
Moreover, a precision matrix estimator $\hat{\Omega}(\cdot)$ is said to be translation invariant if, for any $\bm{b}\in\mathbb{R}^p$, the relation
\[
    \hat{\Omega}(\mathrm{X}+\bm{b}) = \hat{\Omega}(\mathrm{X})
\]
holds whenever $\hat{\Omega}(\mathrm{X})$ and $\hat{\Omega}(\mathrm{X}+\bm{b})$ exist in $\mathcal{S}_{++}^p$. 

\begin{remark}
    For any $\alpha_1,\alpha_2 \ge 0$ and $\bm{b} \in \mathbb{R}^p$, we have $L_{\alpha_1,\alpha_2}^{\gamma} (\bm{\mu}+\bm{b},\Omega;\mathrm{X}+\bm{b}) = L_{\alpha_1,\alpha_2}^{\gamma} (\bm{\mu},\Omega;\mathrm{X})$. 
    Consequently, the set of global minimizers of optimization problem~\eqref{op:gamlas2} is translation equivariant with respect to the location parameter and translation invariant with respect to the precision matrix. 
    We use these properties to set the true location parameter to $\bm{0}$ in the numerical experiments. 
\end{remark}

Moreover, a precision matrix estimator $\hat{\Omega}(\cdot)$ is said to be affine equivariant if, for any $p\times p$ nonsingular matrix $A$ and any $\bm{b}\in\mathbb{R}^p$, the relation
\[
    \hat{\Omega}(A\mathrm{X}+\bm{b})
    =
    A^{-\top}\hat{\Omega}(\mathrm{X})A^{-1}
\]
holds whenever $\hat{\Omega}(\mathrm{X})$ and $\hat{\Omega}(A\mathrm{X}+\bm{b})$ exist in $\mathcal{S}_{++}^p$. 

\begin{remark}
    The set of global minimizers of the objective function of the proposed method is not affine equivariant with respect to the precision matrix. 
    On the other hand, affine equivariance is known to impose upper bounds on the finite sample breakdown points of multivariate location and scatter estimators \cite{D87}. 
    Furthermore, it is shown in~\cite{T10} that when $n \le p+1$ and the observations are in general position, affine-equivariant multivariate location and scatter estimators are necessarily the sample mean and a constant multiple of the sample covariance matrix, respectively.
\end{remark}

\section[Existence and AdBP with known mean]{Existence and AdBP with known mean}\label{sec:mk}
In this section, we assume that $\bm{\mu}$ is known and, without loss of generality, set $\bm{\mu} = \bm{0} \in \mathbb{R}^p$. 
We define the objective function associated with optimization problem~\eqref{op:gamlas2} by 
\[
    L_{\alpha_1, \alpha_2}^\gamma (\Omega) 
    \coloneq -\frac{1}{\gamma} \log\left( \frac{1}{n}\sum_{i=1}^{n} \exp \left( -\frac{\gamma}{2} \bm{x}_i^\top \Omega \bm{x}_i \right) \right) - \frac{1}{2(1+\gamma)}\log|\Omega| + P_{\alpha_1, \alpha_2}(\Omega) \quad (\Omega \in \mathcal{S}_{++}^p) \text{. }
\]
We first discuss conditions under which the optimization problem
\begin{equation}\label{op:mkgamlas2}
    \inf_{\Omega \in \mathcal{S}_{++}^p} \left\{ L_{\alpha_1, \alpha_2}^\gamma (\Omega) \right\}
\end{equation}
admits a minimizer. 

\begin{thm}\label{thm:mkgam_excon}
Let $\gamma>0$ and $\alpha_1, \alpha_2\ge 0$. 
\begin{enumerate}[label=(\arabic*)]
    \item 
    If $\alpha_1=\alpha_2=0$, then $L_{0, 0}^{\gamma}(\cdot)$ does not attain its minimum over $\mathcal{S}_{++}^p$.
    
    \item 
    If $\alpha_1>0$ and $\alpha_2=0$, then $L_{\alpha_1, 0}^{\gamma}(\cdot)$ has a minimizer in $\mathcal{S}_{++}^p$ if and only if
    \[
        x_{ij} \neq 0 \quad \text{for all } i \in [n] \text{ and } j \in [p].
    \]
    
    \item 
    If $\alpha_2>0$, then $L_{\alpha_1, \alpha_2}^{\gamma}(\cdot)$ always has a minimizer in $\mathcal{S}_{++}^p$. 
\end{enumerate}
\end{thm}

Next, for $\alpha_1 \in [0,\infty)$ and $\alpha_2 \in (0,\infty)$, we investigate the boundedness of the estimator $\hat{\Omega}(\cdot)$ defined as a global minimizer of optimization problem~\eqref{op:mkgamlas2}. 
Specifically, we discuss conditions under which $\lambda_1(\hat{\Omega}(\mathrm{Z}))$ and $1/\lambda_p(\hat{\Omega}(\mathrm{Z}))$ are uniformly bounded above over all contaminated datasets $\mathrm{Z}$ for which $\hat{\Omega}(\mathrm{Z}) \in \mathcal{S}_{++}^p$ exists. 

\begin{lem}\label{lem:mkgam_bdcon}
Let $\gamma, \alpha_2 > 0$ and $\alpha_1 \ge 0$. 
\begin{enumerate}[label=(\arabic*)]
    \item 
    For any $m \in \mathbb{N}$, the set $\{ \lambda_1(\hat{\Omega}(\mathrm{Z})) \, : \, \mathrm{Z} \in \mathcal{E}_m(\mathrm{X})\}$ is bounded.
    
    \item 
    For any $m \in \mathbb{N}$, the set $\{ 1 / \lambda_p(\hat{\Omega}(\mathrm{Z})) \, : \, \mathrm{Z} \in \mathcal{E}_m(\mathrm{X})\}$ is bounded.
\end{enumerate}
\end{lem}

\begin{remark}
    Lemma~\ref{lem:mkgam_bdcon}-(1) holds for any stationary point of $L_{\alpha_1, \alpha_2}^\gamma(\cdot)$. 
    Furthermore, as noted in Section~\ref{subsec:MM}, any accumulation point of $\left\{ (\bm{\mu}^{(k)}, \Omega^{(k)} )\right\}_{k \in \mathbb{N}_0}$ is a stationary point of $L_{\alpha_1,\alpha_2}^\gamma(\cdot,\cdot)$. 
\end{remark}

Theorem~\ref{thm:mkgam_excon} and Lemma~\ref{lem:mkgam_bdcon} yield the following result. 

\begin{thm}\label{thm:mkgam_bdp}
Let $\gamma>0$ and $\alpha_1, \alpha_2\ge 0$. 
\begin{enumerate}[label=(\arabic*)]
    \item 
    If $\alpha_1>0$ and $\alpha_2=0$, then $\varepsilon^* \left( \hat{\Omega}(\cdot), \mathrm{X} \right) = 1 / (n+1)$. 
    
    \item 
    If $\alpha_2>0$, then $\varepsilon^* \left( \hat{\Omega}(\cdot), \mathrm{X} \right) = 1$. 
\end{enumerate}
\end{thm}

\begin{remark}
    The $\gamma$-lasso has the redescending property \cite{HFS17}, in the sense that the value of the kernel function in the estimating equation corresponding to an observation converges to zero as the norm of the observation tends to infinity.
    Since the additional penalty term does not depend on the observations, the proposed estimator also has this property. 
    The results of Theorem~\ref{thm:mkgam_bdp} provide a concrete illustration of how robustness in terms of local sensitivity to outliers and robustness measured by the AdBP capture different aspects of estimators. 
\end{remark}

\section[Existence and AdBP with unknown mean]{Existence and AdBP with unknown mean}\label{sec:muk}
In this section, we assume that $\bm{\mu}$ is unknown. 
We first discuss conditions under which optimization problem~\eqref{op:gamlas2} admits a minimizer.  

\begin{thm}\label{thm:mukgam_excon}
Let $\gamma>0$ and $\alpha_1, \alpha_2 \ge 0$. 
\begin{enumerate}[label=(\arabic*)]
    \item 
    If $\alpha_2=0$, then $L_{\alpha_1, 0}^{\gamma}(\cdot,\cdot)$ does not attain its minimum over $\Theta$. 
    
    \item 
    If $\alpha_2>0$, then $L_{\alpha_1, \alpha_2}^{\gamma}(\cdot,\cdot)$ always has a minimizer in $\Theta$. 
\end{enumerate}
\end{thm}

Next, for $\alpha_1 \in [0,\infty)$ and $\alpha_2 \in (0,\infty)$, we investigate the boundedness of the estimator $(\hat{\bm{\mu}}(\cdot),\hat{\Omega}(\cdot))$ defined as a global minimizer of optimization problem~\eqref{op:gamlas2}. 
Specifically, we discuss conditions under which $\|\hat{\bm{\mu}}(\mathrm{Z})\|_2$, $\lambda_1(\hat{\Omega}(\mathrm{Z}))$, and $1/\lambda_p(\hat{\Omega}(\mathrm{Z}))$ are uniformly bounded above over all contaminated datasets $\mathrm{Z}$ for which $(\hat{\bm{\mu}}(\mathrm{Z}),\hat{\Omega}(\mathrm{Z})) \in \Theta$ exists. 

In what follows, we define
\[
\begin{aligned}
    v &\coloneqq \min_{\Omega\in\mathcal S_{++}^p} \left\{ -\frac{1}{2(1+\gamma)}\log|\Omega| + \frac{\alpha_1}{2} \|\Omega-\operatorname{diag}(\Omega)\|_1 + \frac{\alpha_2}{2}\operatorname{Tr}[\Omega] \right\} \in \mathbb{R} \text{, }\\
    v_\mathrm{X} &\coloneq \min_{(\bm{\mu}, \Omega) \in \Theta} L_{\alpha_1,\alpha_2}^{\gamma} (\bm{\mu},\Omega;\mathrm{X}) \in \mathbb{R} \text{, }\\
    A_\mathrm{X} &\coloneqq n\exp \left(-\gamma(v_{\mathrm{X}}-v)\right) \text{. }
\end{aligned}
\]

\begin{lem}\label{lem:mukgam_bdcon}
Let $\gamma, \alpha_2 > 0$ and $\alpha_1 \ge 0$.
\begin{enumerate}[label=(\arabic*)]
    \item
    For any $m \in \mathbb{N}$, the set
    $\{ \lambda_1(\hat{\Omega}(\mathrm{Z})) \, : \, \mathrm{Z} \in \mathcal{E}_m(\mathrm{X}) \}$
    is bounded.

    \item
    For any $m \in \mathbb{N}$, the set
    $\{ 1 / \lambda_p(\hat{\Omega}(\mathrm{Z})) \, : \, \mathrm{Z} \in \mathcal{E}_m(\mathrm{X}) \}$
    is bounded.

    \item
    For any $m \in \mathbb{N}$ satisfying $m < A_\mathrm{X}$, the set
    $\{ \|\hat{\bm{\mu}}(\mathrm{Z})\|_2 \, : \, \mathrm{Z} \in \mathcal{E}_m(\mathrm{X}) \}$
    is bounded.

    \item
    For any $m \in \mathbb{N}$ satisfying $m > A_\mathrm{X}$, the set
    $\{ \|\hat{\bm{\mu}}(\mathrm{Z})\|_2 \, : \, \mathrm{Z} \in \mathcal{E}_m(\mathrm{X}) \}$
    is unbounded.
\end{enumerate}
\end{lem}

Theorem~\ref{thm:mukgam_excon} and Lemma~\ref{lem:mukgam_bdcon} yield the following result. 

\begin{thm}\label{thm:mukgam_bdp}
Let $\gamma > 0$ and $\alpha_1 \ge 0$.
If $\alpha_2>0$, then 
\[
    \varepsilon^* \left( \left(\hat{\bm{\mu}}(\cdot), \hat{\Omega}(\cdot) \right), \mathrm{X} \right) \in \left(\frac{\lceil A_\mathrm{X} \rceil - 1}{n + \lceil A_\mathrm{X} \rceil - 1}, \frac{\lfloor A_\mathrm{X} \rfloor + 1}{n + \lfloor A_\mathrm{X} \rfloor + 1} \right]. 
\] 
\end{thm}

\begin{remark}
    Lemma~\ref{lem:mukgam_bdcon} shows that the proposed precision matrix estimator does not break down even when the mean is unknown. 
    Thus, the breakdown of the joint estimator is attributable to the breakdown of the mean estimator. 
\end{remark}

The following corollary is an immediate consequence of Theorem~\ref{thm:mukgam_bdp}. 

\begin{cor}
Let $\gamma > 0$ and $\alpha_1 \ge 0$.
If $\alpha_2>0$ and $A_\mathrm{X} \notin \mathbb{N}$, then 
\[
    \varepsilon^* \left( \left(\hat{\bm{\mu}}(\cdot), \hat{\Omega}(\cdot) \right), \mathrm{X} \right) = \frac{\lceil A_\mathrm{X} \rceil}{n + \lceil A_\mathrm{X} \rceil}. 
\] 
\end{cor}

The smaller the value of $A_\mathrm{X}$, the lower the AdBP of the mean estimator.
The following result provides bounds on $A_\mathrm{X}$. 
\begin{prop}\label{prop:eva_ub}
    Let $n \geq 2$, $\gamma > 0$, $\alpha_1 \geq 0$, and
    $\alpha_2 > 0$.
    For $\mathrm{X} = (\bm{x}_1, \ldots, \bm{x}_n)$, define
    \[
        \Delta_\mathrm{X} \coloneq \min_{i \neq i'} \|\bm{x}_i - \bm{x}_{i'}\|_2.
    \]
    Then,
    \[
        A_\mathrm{X} \le 1 + (n-1) \left( 1 + \frac{\Delta_\mathrm{X}^2}{4\alpha_2}
        \right)^{-\gamma / \left\{2(1+\gamma)\right\}}.
    \]
\end{prop}

\begin{remark}
    For fixed $n$, $\gamma$, $\alpha_1$, and $\alpha_2$, as $\Delta_\mathrm{X} \to \infty$, we have $A_\mathrm{X} \to 1$, and the AdBP of $\hat{\bm{\mu}}$ converges to $2/(n+2)$. 
    For example, if $\mathrm{X}$ is a realization of an i.i.d. sample of size $n$ from $\mathcal{N}_p(\bm{0},I_p)$, the pairwise distances between observations are approximately $\sqrt{2p}$ with high probability for large $p$. 
    Consequently, the AdBP can be as low as $2/(n+2)$ even in the absence of contamination. 
\end{remark}

\section{Numerical experiments}\label{sec:numex}
In Sections~\ref{subsec:numex_mk} and \ref{subsec:numex_muk}, we conduct two types of numerical experiments to compare the heuristic estimates obtained by the MM algorithms for the $\gamma$-lasso and the proposed method. 
In Section~\ref{subsec:numex_mk}, we compare the results for the two methods under configurations of data points for which the $\gamma$-lasso has no global minimizer. 
In Section~\ref{subsec:numex_muk}, we consider both estimators
with an unknown mean and generate data from either a Huber contamination model or a $t$-distribution with a small number of degrees of freedom. 
We compare the estimation accuracy of the two methods in terms of the graph structure and the precision matrix up to a scalar multiple (precision structure). 

\subsection[Known mean case]{Known mean case}\label{subsec:numex_mk}
\subsubsection{Data generation settings}\label{subsubsec:numex_mk_dgp}
We set $p=100$ and $N=100$ and generate a dataset $\mathrm{Z} = (\bm{z}_1, \ldots, \bm{z}_N)$ as follows. 
\begin{enumerate}
    \item 
    Generate an i.i.d. sample $(\bm{x}_1,\ldots,\bm{x}_N)$ from $\mathcal{N}_p(\bm{0}, I_p)$. 

    \item 
    Let
    \[
        (i^*, j^*) \coloneq \operatorname*{arg\,min}_{(i,j)\in[N]\times[p]} |x_{ij}|
    \]
    and set
    \[
        z_{ij} \coloneq
        \begin{cases}
            0 & ((i,j)=(i^*,j^*)) \text{, }\\
            x_{ij} & (\text{otherwise}) \text{. }
        \end{cases}
    \]
\end{enumerate}

\begin{remark}
    From the proof of Theorem~\ref{thm:mkgam_excon}-(2), for $\alpha_1 \in (0,\infty)$, letting
    \[
        \Omega_t \coloneq \operatorname{diag}(\bm{1}_p + (t-1) \, \bm{e}_{j^*}) \qquad (t \in (1, \infty)) \text{, }
    \]
    we have $L_{\alpha_1, 0}^\gamma (\Omega_t) \to -\infty$ as $t\to \infty$. 
    Hence, the $\gamma$-lasso has no global minimizer, whereas the proposed method has a global minimizer. 
\end{remark}

\subsubsection{Evaluation metrics}
We set the true precision structure to that represented by $I_p$. 
We also set $\alpha_1 = \alpha_1^{(10)}$, where $\alpha_1^{(10)}$
is defined in Appendix~A. 

We repeat the data generation procedure described in Section~\ref{subsubsec:numex_mk_dgp} $N_R = 100$ times and denote by $\widetilde{\Omega}^{(10,r)}$ the heuristic estimate of the precision matrix obtained by the MM algorithm in the $r$-th trial for $r \in [N_R]$. 
The estimation error for the precision structure is measured by
\begin{equation}\label{eq:ev1}
    \left\| \frac{I_p}{p} - \frac{\widetilde{\Omega}^{(10,r)}}{\operatorname{Tr}[\widetilde{\Omega}^{(10,r)}]} \right\|_\mathrm{F} \text{. }
\end{equation}

\subsubsection{Results: Behavior of the MM algorithm in the absence of a global minimizer}
\begin{figure}[t]
  \centering
  \includegraphics[width=\linewidth]{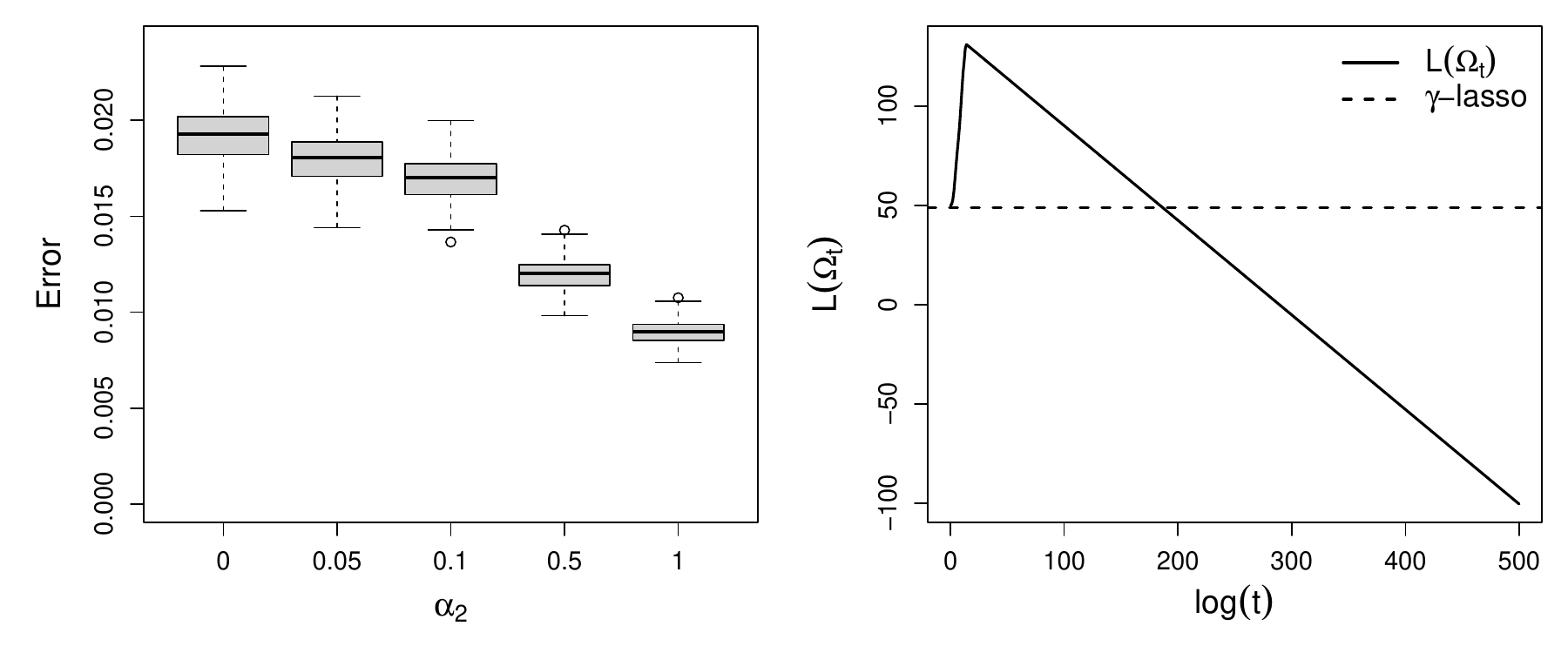}
  \caption{
    The left panel shows boxplots of the estimation errors for the    precision structure over $N_R = 100$ trials. 
    The horizontal and vertical axes represent $\alpha_2$
    and \eqref{eq:ev1}, respectively. 
    The solid line in the right panel shows 
    $L_{\alpha_1,0}^\gamma(\Omega_t)$ as a function of $\log{t}$ 
    for some $r_0 \in [N_R]$. 
    The horizontal dashed line represents $L_{\alpha_1,0}^\gamma(\widetilde{\Omega}^{(10,r_0)})$ 
    obtained with $\alpha_2=0$ in the same trial. 
    The other settings are $p = N = 100$, $\gamma = 0.05$, and $\alpha_1 = \alpha_1^{(10)}$. 
  }
  \label{fig:muknown}
\end{figure}

We set $\gamma = 0.05$. 
Despite the nonexistence of a global minimizer of the $\gamma$-lasso 
objective function, the sequence generated by the MM updates 
converged numerically to a stationary point. 

The left panel of Fig.~\ref{fig:muknown} shows boxplots of the estimation errors for the precision structure for each $\alpha_2 \in \{0, 0.05, 0.1, 0.5, 1\}$. 
The estimation error for the precision structure tends to decrease as $\alpha_2$ increases. 
However, given the scale of the vertical axis, the differences in estimation error across the values of $\alpha_2$ are not large. 

The right panel of Fig.~\ref{fig:muknown} plots $L_{\alpha_1,0}^\gamma(\Omega_t)$ against $\log{t}$ for some $r_0 \in [N_R]$. 
The horizontal dashed line represents the objective function value 
$L_{\alpha_1,0}^\gamma(\widetilde{\Omega}^{(10,r_0)})$ obtained with $\alpha_2=0$ in the same trial. 
Moreover, $L_{\alpha_1,0}^\gamma(\Omega_t)$ decreases approximately 
linearly with $\log{t}$, which is consistent with the theoretical result. 

\subsection[Unknown mean case]{Unknown mean case}\label{subsec:numex_muk}
\subsubsection{Data generation settings}\label{subsubsec:numex_muk_dgp}
For $p \in \{80, 100, 120\}$ and $N=100$, we consider the following two types of data-generating distributions (\texttt{x\_type}$=1, 2$). 
\begin{description}
  \item[(\texttt{x\_type}$=1$)]
    $(1-\varepsilon)\,\mathcal{N}_{p} \left(\bm{0}, \left(\Omega^{(r)} \right)^{-1} \right) + \varepsilon\,\mathcal{N}_{p}(\eta \bm{1}_p, I_p)$ \text{, }
  \item[(\texttt{x\_type}$=2$)]
    $t_{p,\nu} \left(\bm{0},(\nu-2)/\nu \cdot \left(\Omega^{(r)}\right)^{-1} \right)$ \text{. }
\end{description}
Here, $\varepsilon \in \{0.05,0.1,0.3\}$ and $\eta \in \{10\}$, and $t_{p,\nu}(\bm{0}, (\nu-2)/\nu \cdot \Omega^{-1})$ denotes the $p$-dimensional $t$-distribution with location parameter $\bm{0}$, covariance matrix $\Omega^{-1} \in \mathcal{S}_{++}^p$, and $\nu \in \{3,5,10\}$ degrees of freedom. 
For $r \in [N_R]$, $\Omega^{(r)}$ denotes the true precision matrix in the $r$-th trial and is generated as a highly sparse precision matrix distinct from $I_p$. 
See Appendix~B for the generation procedure for $\Omega^{(r)}$. 

The setting \texttt{x\_type}$=1$ corresponds to the Huber contamination model, where $\mathcal{N}_p(\bm{0},(\Omega^{(r)})^{-1})$ is the uncontaminated distribution, $\mathcal{N}_p(\eta\bm{1}_p,I_p)$ is the contaminating distribution, $\varepsilon$ is the contamination proportion, and $|\eta|$ controls the separation between the centers of the two distributions. 
The setting \texttt{x\_type}$=2$ corresponds to the case where the underlying distribution itself is heavy-tailed. 

\subsubsection{Evaluation metrics}\label{subsubsec:em_muk}
We set the true location parameter to $\bm{0}\in\mathbb{R}^{p}$ and the true precision structure in the $r$-th trial to that represented by $\Omega^{(r)}$. 
We vary $\alpha_1$ over $\{\alpha_1^{(\ell)}\}_{\ell \in [20]}$ defined in Appendix~A. 

We repeat the data generation procedure described in Section~\ref{subsubsec:numex_muk_dgp} $N_R = 100$ times. 
For each generated dataset, we apply the MM algorithm with each $\alpha_1 \in \{\alpha_1^{(\ell)}\}_{\ell \in [20]}$. 
Let $\widetilde{\Omega}^{(\ell,r)}$ denote the resulting heuristic estimate of the precision matrix in the $r$-th trial 
with $\alpha_1=\alpha_1^{(\ell)}$. 
We evaluate the estimation accuracy of both methods from the following two perspectives. 

\begin{itemize}[leftmargin=*, itemsep=1em]
    \item \textbf{Accuracy of graph structure estimation.}

    For each $\ell \in [20]$ and $r \in [N_R]$, we define the true positive rate (TPR) and false positive rate (FPR) as
    \[
        \mathrm{TPR}_{\ell}^{(r)} 
        \coloneq \frac{ \displaystyle \sum_{1\le j<k\le p} \mathbb{I}\left( \Omega_{jk}^{(r)}\neq 0,\ \widetilde{\Omega}_{jk}^{(\ell,r)}\neq 0 \right) }{ \displaystyle \sum_{1\le j<k\le p} \mathbb{I}\left(\Omega_{jk}^{(r)}\neq 0\right) }, \qquad
        \mathrm{FPR}_{\ell}^{(r)} 
        \coloneq \frac{ \displaystyle \sum_{1\le j<k\le p}  \mathbb{I}\left( \Omega_{jk}^{(r)}=0,\ \widetilde{\Omega}_{jk}^{(\ell,r)}\neq 0 \right)
        }{ \displaystyle \sum_{1\le j<k\le p} \mathbb{I}\left(\Omega_{jk}^{(r)}=0\right) }, 
    \]
    respectively, where $\mathbb{I}(\cdot)$ denotes the indicator function. 
    Furthermore, let
    \[
        \overline{\mathrm{TPR}}_\ell \coloneq \frac{1}{N_R} \sum_{r \in [N_R]} \mathrm{TPR}_{\ell}^{(r)}, \qquad
        \overline{\mathrm{FPR}}_\ell \coloneq \frac{1}{N_R} \sum_{r \in [N_R]} \mathrm{FPR}_{\ell}^{(r)} \text{. }
    \]
    We construct the mean ROC curve by connecting the points $\{(\overline{\mathrm{FPR}}_\ell, \overline{\mathrm{TPR}}_\ell)\}_{\ell \in [20]}$ in increasing order of $\ell$. 
    The accuracy of graph structure estimation is evaluated through an overall comparison of the mean ROC curves. 

    \begin{remark}
        Since the range of $\alpha_1$ considered in the numerical experiments is limited, the mean ROC curves do not necessarily cover the entire range of FPR values. 
        Therefore, we do not use the area under the mean ROC curve as an evaluation metric. 
    \end{remark}

    \item \textbf{Accuracy of precision structure estimation.}

    For each $\ell \in [20]$, we define the estimation error for the precision structure as
    \[
        \mathrm{Error}_\ell \coloneq \sqrt{\frac{1}{N_R} \sum_{r \in [N_R]} \left\| \frac{\Omega^{(r)}}{\operatorname{Tr}[\Omega^{(r)}]} - \frac{\widetilde{\Omega}^{(\ell,r)}}{\operatorname{Tr}[\widetilde{\Omega}^{(\ell,r)}]} \right\|_\mathrm{F}^2} \text{. }
    \]
    We construct a curve by connecting the points $\{(\overline{\mathrm{FPR}}_\ell, \mathrm{Error}_\ell)\}_{\ell \in [20]}$ in increasing order of $\ell$. 
    The accuracy of precision structure estimation by both methods is evaluated through an overall comparison of the resulting curves. 
\end{itemize}

\subsubsection{Results: Effect of the additional penalty on estimation accuracy}
\begin{figure}[t]
  \centering
  \includegraphics[width=\linewidth]{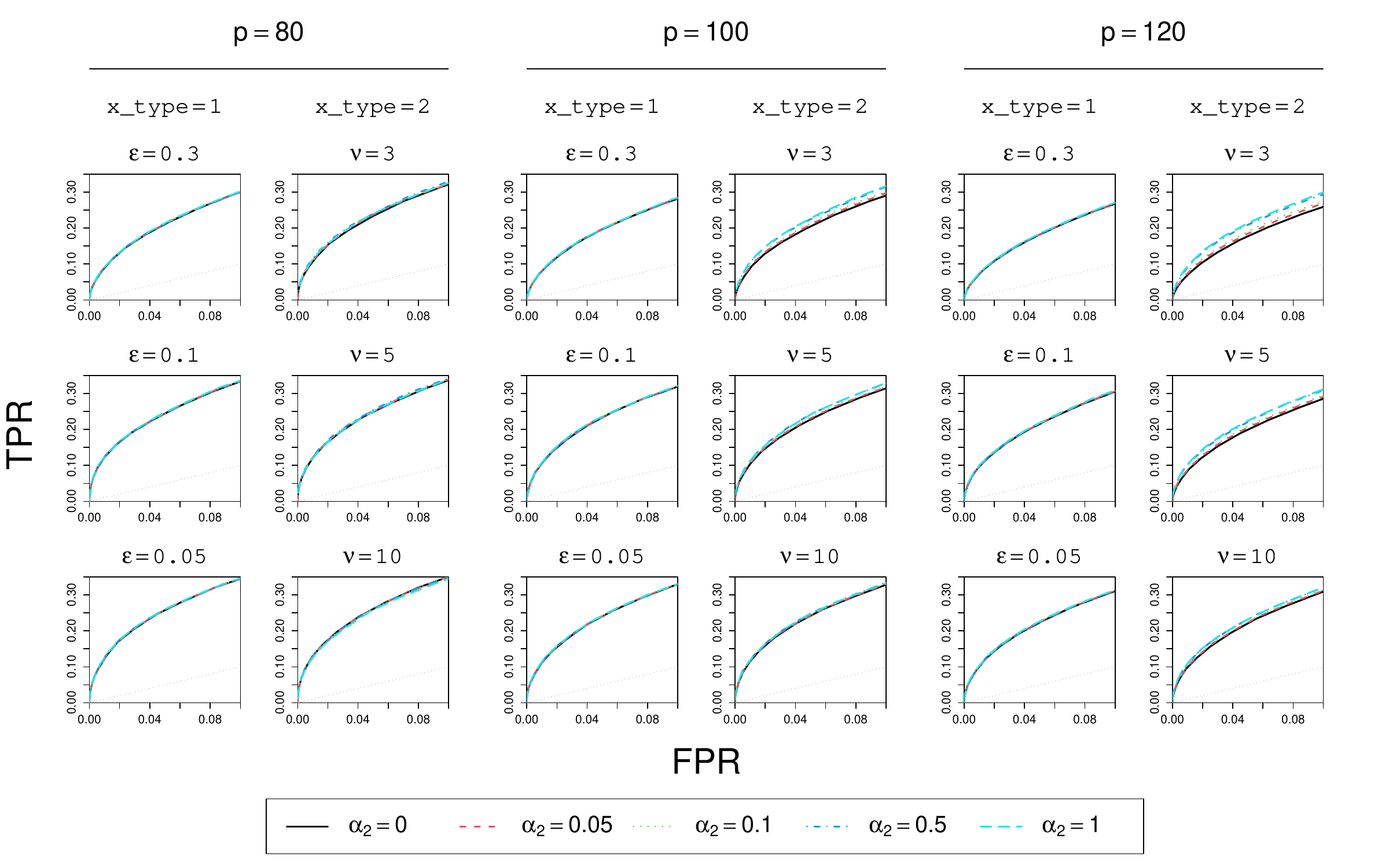}
  \caption{Mean ROC curves for $p \in \{ 80, 100, 120 \}$ from left to right. 
  The horizontal and vertical axes represent the mean FPR and mean TPR, respectively. 
  In each block, the left column shows the results for \texttt{x\_type}$=1$ with $\varepsilon=0.3$, $0.1$, and $0.05$ from top to bottom, and the right column shows those for \texttt{x\_type}$=2$ with $\nu=3$, $5$, and $10$ from top to bottom. 
  The other settings are $\eta = 10$, $N = 100$, $\gamma = 0.02$, and $N_R = 100$. }
  \label{fig:roc_allp}
\end{figure}

\begin{figure}[t]
  \centering
  \includegraphics[width=\linewidth]{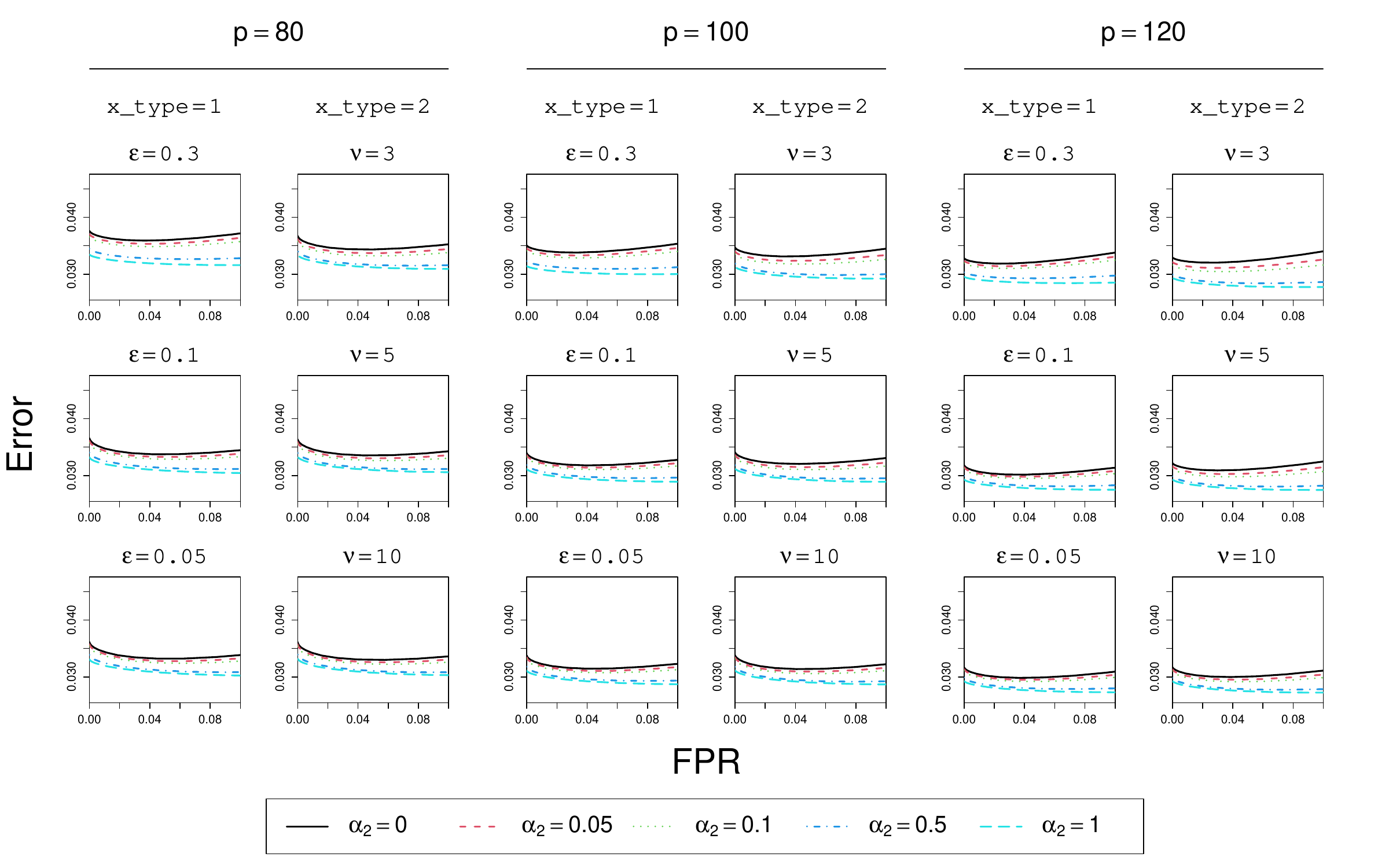}
  \caption{Estimation errors for the precision structure for $p \in \{80, 100, 120\}$ from left to right. 
    The horizontal and vertical axes represent the mean FPR and $\mathrm{Error}_\ell$, respectively. 
    In each block, the left column shows the results for \texttt{x\_type}$=1$ with $\varepsilon=0.3$, $0.1$, and $0.05$ from top to bottom, and the right column shows those for \texttt{x\_type}$=2$ with $\nu=3$, $5$, and $10$ from top to bottom. 
    The other settings are $\eta = 10$, $N = 100$, $\gamma = 0.02$, and $N_R = 100$. }
  \label{fig:norm_allp}
\end{figure}

We set $\gamma = 0.02$ and vary $\alpha_2$ over $\{0, 0.05, 0.1, 0.5, 1\}$. 

\begin{itemize}[leftmargin=*, itemsep=1em]
    \item \textbf{Accuracy of graph structure estimation.}

    Fig.~\ref{fig:roc_allp} shows the mean ROC curves for $p \in \{80, 100, 120\}$ under various data generating settings. 
    
    For \texttt{x\_type}$=1$, the differences in the mean ROC curves 
    across the values of $\alpha_2$ are very small under all settings, 
    indicating that the effect of $\alpha_2$ on the accuracy 
    of graph structure estimation is limited. 
    
    In contrast, for \texttt{x\_type}$=2$, larger values of $\alpha_2$ 
    generally yield higher mean ROC curves, indicating an improvement 
    in the accuracy of graph structure estimation. 
    This tendency is particularly pronounced when the degrees of freedom are small. 
    Furthermore, the differences in the mean ROC curves across the values of $\alpha_2$ are relatively small for $p=80$, whereas more pronounced differences are observed for $p \in \{100,120\}$. 

    \item \textbf{Accuracy of precision structure estimation.}

    Fig.~\ref{fig:norm_allp} shows the errors in estimating the precision structure for $p \in \{80, 100, 120\}$ under various data generating settings. 
    
    For \texttt{x\_type}$=1$, the estimation error tends to decrease as $\alpha_2$ increases. 
    This tendency is consistently observed across all values of $\varepsilon$ and $p$ considered. 
    
    For \texttt{x\_type}$=2$, the estimation error also tends to decrease as $\alpha_2$ increases. 
    This tendency is consistently observed across all values of $\nu$ and $p$ considered. 
    Unlike the results for the mean ROC curves, the extent of improvement in estimation accuracy due to an increase in $\alpha_2$ does not vary substantially with $\nu$. 
\end{itemize}

\section{Proofs}\label{sec:proof}
\subsection{Proof of Theorem~\ref{thm:mkgam_excon}}
\begin{proof}[Proof of Theorem~\ref{thm:mkgam_excon}]
    \noindent\textbf{(1)}
    Suppose that there exists an $i_0 \in [n]$ such that $\bm{x}_{i_0} \neq \bm{0} \in \mathbb{R}^p$. 
    Consider $\Omega \in \mathcal{S}_{++}^p$ such that $\bm{\gamma}_1(\Omega)$ is orthogonal to $\bm{x}_{i_0}$. 
    Then,
    \[
        \bm{x}_{i_0}^\top \Omega \bm{x}_{i_0} = \sum_{j \neq 1} \lambda_j(\Omega) \left( \bm{\gamma}_j(\Omega)^\top \bm{x}_{i_0} \right)^2 \text{, }
    \]
    which is independent of $\lambda_1(\Omega)$. 
    Moreover,
    \[
        -\frac{1}{\gamma}\log\left( \frac{1}{n}\sum_{i=1}^n \exp\left(-\frac{\gamma}{2}\bm{x}_i^\top\Omega\bm{x}_i\right) \right)
        \le -\frac{1}{\gamma}\log\left( \frac{1}{n} \exp\left(- \frac{\gamma}{2}\bm{x}_{i_0}^\top\Omega\bm{x}_{i_0}\right) \right) \text{, }
    \]
    where the right-hand side is constant with respect to $\lambda_1(\Omega)$. 
    
    Consequently, 
    \[
        L_{0,0}^\gamma(\Omega)
        \le -\frac{1}{\gamma}\log\left( \frac{1}{n} \exp\left(- \frac{\gamma}{2}\bm{x}_{i_0}^\top\Omega\bm{x}_{i_0}\right) \right) -\frac{1}{2(1+\gamma)}\log|\Omega| 
        \to -\infty 
        \qquad (\lambda_1(\Omega) \to \infty) \text{. }
    \]
    Since $L_{0,0}^\gamma(\Omega)>-\infty$ for every
    $\Omega \in \mathcal{S}_{++}^p$, the function
    $L_{0,0}^\gamma(\cdot)$ does not attain its minimum
    over $\mathcal{S}_{++}^p$. 
    The case where $\bm{x}_i=\bm{0}\in\mathbb{R}^p$ for all $i\in[n]$ can be treated similarly. 
    
    \noindent\textbf{(2)}
    We first prove the necessity of the condition by contraposition. 
    Suppose that there exist $i_0 \in [n]$ and $j_0 \in [p]$ such that $x_{i_0, j_0}=0$. 
    For $t \in (1,\infty)$, consider
    \[
        \Omega_t 
        \coloneq \operatorname{diag}(\bm{1}_p+(t-1) \, \bm{e}_{j_0}) \text{. }
    \]
    Then, by an argument analogous to that in the proof of Theorem~\ref{thm:mkgam_excon}-(1), $L_{\alpha_1,0}^\gamma(\Omega_t) \to -\infty$ as $t \to \infty$, and hence $L_{\alpha_1,0}^\gamma$ does not attain its minimum over $\mathcal{S}_{++}^p$. 

    Next, we establish the sufficiency of the condition. 
    We show that, for every $c \in \mathbb{R}$, the sublevel
    set of $L_{\alpha_1,0}^\gamma(\cdot)$ defined by
    \[
        \mathcal{C}_c^{-}(L_{\alpha_1,0}^\gamma(\cdot))
        \coloneq
        \left\{
        \Omega\in\mathcal{S}_{++}^p:
        L_{\alpha_1,0}^\gamma(\Omega)\le c
        \right\}
    \]
    is compact. 
    
    For every $\Omega \in \mathcal{S}_{++}^p$, the first term of $L_{\alpha_1,0}^\gamma(\Omega)$ satisfies, by the log-sum-exp inequality,
    \[
        -\frac{1}{\gamma}\log\!\left(
        \frac{1}{n}\sum_{i=1}^n
        \exp\left(-\frac{\gamma}{2}
        \bm{x}_i^\top\Omega\bm{x}_i\right)
        \right)
        \ge \frac{1}{2}
        \min\{\bm{x}_i^\top\Omega\bm{x}_i\}_{i\in[n]}
        \ge 0
        \text{. }
    \]
    Moreover, the third term of $L_{\alpha_1,0}^\gamma(\Omega)$ satisfies $P_{\alpha_1,0}(\Omega)\ge 0$. 
    Consequently,
    \[
        L_{\alpha_1,0}^\gamma(\Omega)
        \ge -\frac{1}{2(1+\gamma)}\log|\Omega|
        \to \infty \qquad (|\Omega|\downarrow 0) \text{. }
    \]
    Therefore, for any convergent sequence $\{\Omega_\ell\}_{\ell \in \mathbb{N}}$ in $\mathcal{C}_c^{-}(L_{\alpha_1,0}^\gamma(\cdot))$ such that $\Omega_\ell \to \Omega^\dagger \in\mathcal{S}^p$, we have $\Omega^\dagger \in \mathcal{S}_{++}^p$. 
    Furthermore, the continuity of $L_{\alpha_1,0}^\gamma (\cdot)$ implies that $L_{\alpha_1,0}^\gamma(\Omega^\dagger)\le c$. 
    Thus, $\mathcal{C}_c^{-}(L_{\alpha_1,0}^\gamma(\cdot))$ is closed. 
    
    We next establish the boundedness of $\mathcal{C}_c^{-}(L_{\alpha_1,0}^\gamma(\cdot))$. 
    Define
    \[
        a_\mathrm{X} \coloneq \min_{(i, j) \in [n] \times [p]} \{x_{ij}^2\} \text{, } \quad 
        b_\mathrm{X} \coloneq \max_{i \in [n]} \max_{j \neq k} \{|x_{ij} x_{ik}|\} \text{, } \quad 
        d_\Omega \coloneq \operatorname{Tr}[\Omega] \text{, } \quad 
        r_\Omega\coloneq\|\Omega-\operatorname{diag}(\Omega)\|_1 \text{, }
    \]
    and consider $d_\Omega \to \infty$. 
    For every $i\in[n]$,
    \[
        \bm{x}_i^\top \Omega \bm{x}_i 
        = \sum_{j \in [p]} \Omega_{jj} x_{ij}^2 + \sum_{j\neq k} \Omega_{jk} x_{ij}x_{ik} 
        \ge a_\mathrm{X} d_\Omega - b_\mathrm{X} r_\Omega \text{. }
    \]
    Moreover, by the arithmetic-geometric mean inequality, $|\Omega|^{1/p} \le d_\Omega / p$, which implies that
    \[
        -\log|\Omega|
        \ge -p\log\left(\frac{d_\Omega}{p}\right)
        \text{. }
    \] 
    Since $a_\mathrm{X} > 0$ by assumption, we can choose $\kappa \in (0,\infty)$ such that $a_\mathrm{X} - b_\mathrm{X}\kappa > 0$.
    If $r_\Omega \le \kappa d_\Omega$, then
    \[
        \begin{aligned}
            L_{\alpha_1,0}^\gamma(\Omega)
            &\ge
            \frac{1}{2}
            \min\{\bm{x}_i^\top\Omega\bm{x}_i\}_{i\in[n]}
            -\frac{1}{2(1+\gamma)}\log|\Omega|\\
            &\ge
            \frac{1}{2}(a_\mathrm{X} d_\Omega - b_\mathrm{X} r_\Omega) -\frac{p}{2(1+\gamma)} \log\left(\frac{d_\Omega}{p}\right)\\
            &\ge \frac{1}{2}(a_\mathrm{X} - b_\mathrm{X} \kappa)d_\Omega -\frac{p}{2(1+\gamma)} \log\left(\frac{d_\Omega}{p}\right) \to\infty \qquad(d_\Omega \to \infty) \text{. }
        \end{aligned}
    \]
    On the other hand, if $r_\Omega > \kappa d_\Omega$, then
    \[
        \begin{aligned}
            L_{\alpha_1,0}^\gamma(\Omega)
            &\ge -\frac{1}{2(1+\gamma)}\log|\Omega| +\frac{\alpha_1}{2} r_\Omega\\
            &\ge -\frac{p}{2(1+\gamma)} \log\left(\frac{d_\Omega}{p}\right) +\frac{\alpha_1\kappa}{2}d_\Omega \to\infty \qquad(d_\Omega \to \infty) \text{. }
        \end{aligned}
    \]

    Therefore, $\mathcal{C}_c^{-}(L_{\alpha_1,0}^\gamma(\cdot))$ is compact. 
    By continuity of $L_{\alpha_1,0}^\gamma$, a minimizer exists in $\mathcal{S}_{++}^p$. 

    \noindent\textbf{(3)}
    The proof is analogous to that of Theorem~\ref{thm:mkgam_excon}-(2). 
\end{proof}

\subsection{Proof of Lemma~\ref{lem:mkgam_bdcon}}
\begin{proof}[Proof of Lemma~\ref{lem:mkgam_bdcon}]
    \noindent\textbf{(1)}
    For any $\hat{\Omega} \in \operatorname*{arg\,min}_{\Omega \in \mathcal{S}_{++}^p} L_{\alpha_1,\alpha_2}^\gamma(\Omega;\mathrm{Z})$, the first order necessary condition for optimality implies
    that there exists $T(\hat{\Omega}) \in \mathcal{S}^p$ satisfying 
    \[
        \begin{aligned}
            T(\hat{\Omega})_{jj}
            &= 0
            \quad \text{for all } j \in [p],\\
            T(\hat{\Omega})_{jk}
            &\in
            \begin{cases}
                \{\operatorname{sign}(\hat{\Omega}_{jk})\}
                & (\hat{\Omega}_{jk} \neq 0),\\
                [-1,1]
                & (\hat{\Omega}_{jk} = 0),
            \end{cases}
            \quad \text{for all } j,k\in[p] \text{ with } j\neq k,
        \end{aligned}
    \]
    such that
    \begin{equation}\label{eq:steqmkgamlas}
        \sum_{i=1}^{N}
        w_i(\bm{0},\hat{\Omega})
        \bm{z}_i\bm{z}_i^\top
        -\frac{1}{1+\gamma}\hat{\Omega}^{-1}
        +\alpha_1 T(\hat{\Omega})
        +\alpha_2 I_p
        =0_{p\times p} \text{. }
    \end{equation}
    From \eqref{eq:steqmkgamlas}, we have
    \[
        \begin{aligned}
            & \frac{1}{1+\gamma} \hat{\Omega}^{-1} = \sum_{i=1}^{N} w_i (\bm{0}, \hat{\Omega}) \bm{z}_i \bm{z}_i^\top + \alpha_1 T(\hat{\Omega}) + \alpha_2 I_p \\
            \iff& \frac{1}{1+\gamma} I_p = \sum_{i=1}^{N} w_i (\bm{0}, \hat{\Omega}) \bm{z}_i \bm{z}_i^\top \hat{\Omega} + \alpha_1 T(\hat{\Omega})\hat{\Omega} + \alpha_2 \hat{\Omega} \\
            \implies& \frac{p}{1+\gamma} = \sum_{i=1}^{N} w_i (\bm{0}, \hat{\Omega}) \bm{z}_i^\top \hat{\Omega} \bm{z}_i + \alpha_1 \operatorname{Tr}[T(\hat{\Omega})\hat{\Omega}] + \alpha_2 \operatorname{Tr}[\hat{\Omega}] \text{. }
        \end{aligned}
    \]
    Since $\sum_{i=1}^{N} w_i(\bm{0},\hat{\Omega}) \bm{z}_i^\top\hat{\Omega}\bm{z}_i\ge 0$ and
    \[
        \operatorname{Tr} \left[T(\hat{\Omega})\hat{\Omega} \right] 
        = \sum_{j \neq k} T(\hat{\Omega})_{jk}\hat{\Omega}_{kj}
        = \left\| \hat{\Omega} - \operatorname{diag}(\hat{\Omega}) \right\|_1 \ge 0 \text{, }
    \]
    we obtain
    \[
        \lambda_1(\hat{\Omega})
        \le \operatorname{Tr}[\hat{\Omega}]
        \le \frac{p}{(1+\gamma)\alpha_2} \text{. }
    \]

    \noindent\textbf{(2)}
    For any $\hat{\Omega} \in \operatorname*{arg\,min}_{\Omega \in \mathcal{S}_{++}^p} L_{\alpha_1,\alpha_2}^\gamma(\Omega)$ and $\Omega \in \mathcal{S}_{++}^p$, we have
    \[
        \begin{aligned}
            v_\mathrm{X,\Omega} 
            &\coloneq -\frac{1}{\gamma} \log\left( \frac{1}{N}\sum_{i=1}^{n} \exp \left( -\frac{\gamma}{2} \bm{x}_i^\top \Omega \bm{x}_i \right) \right) - \frac{1}{2(1+\gamma)}\log|\Omega| + P_{\alpha_1, \alpha_2}(\Omega) \\
            &\ge -\frac{1}{\gamma} \log\left( \frac{1}{N}\sum_{i=1}^{N} \exp \left( -\frac{\gamma}{2} \bm{z}_i^\top \Omega \bm{z}_i \right) \right) - \frac{1}{2(1+\gamma)}\log|\Omega| + P_{\alpha_1, \alpha_2}(\Omega) \\
            &\ge -\frac{1}{\gamma} \log\left( \frac{1}{N}\sum_{i=1}^{N} \exp \left( -\frac{\gamma}{2} \bm{z}_i^\top \hat{\Omega} \bm{z}_i \right) \right) - \frac{1}{2(1+\gamma)}\log|\hat{\Omega}| + P_{\alpha_1, \alpha_2}(\hat{\Omega}) \\
            &\ge -\frac{1}{2(1+\gamma)} \log |\hat{\Omega}| \text{. }
        \end{aligned}
    \]
    Note that $v_\mathrm{X,\Omega}$ is finite and depends on $m$, but is independent of the contaminating observations $\bm{y}_i \, (i\in[m])$. 
    Combining the preceding bound on $v_\mathrm{X,\Omega}$ with the proof of Lemma~\ref{lem:mkgam_bdcon}-(1), we obtain
    \[
        \lambda_p(\hat{\Omega})
        \ge \frac{|\hat{\Omega}|}{\lambda_1(\hat{\Omega})^{p-1}}
        \ge \exp \left(-2(1+\gamma)v_\mathrm{X,\Omega} \right)
        \left(\frac{(1+\gamma)\alpha_2}{p}\right)^{p-1}
        > 0 \text{. }
    \]
\end{proof}

\subsection{Proof of Theorem~\ref{thm:mkgam_bdp}}
\begin{proof}[Proof of Theorem~\ref{thm:mkgam_bdp}]
    \noindent\textbf{(1)}
    Consider a contaminating observation $\bm{y}_1\in\mathbb{R}^p$ with at least one zero component. 
    The result follows from Theorem~\ref{thm:mkgam_excon}-(2). 

    \noindent\textbf{(2)}
    The result follows from Theorem~\ref{thm:mkgam_excon}-(3) and Lemma~\ref{lem:mkgam_bdcon}. 
\end{proof}

\subsection{Proof of Theorem~\ref{thm:mukgam_excon}}
\begin{proof}[Proof of Theorem~\ref{thm:mukgam_excon}]
    \noindent\textbf{(1)}
    Consider $\bm{\mu} \in \mathbb{R}^p$ such that $\mu_{j_0} = x_{i_0,j_0}$ for some $i_0\in[n]$ and $j_0\in[p]$. 
    For $t\in(1,\infty)$, consider
    \[
        \Omega_t \coloneq \operatorname{diag}(\bm{1}_p+(t-1)\bm{e}_{j_0}) \text{. }
    \]
    Then, by an argument analogous to that in the proof of Theorem~\ref{thm:mkgam_excon}-(1), $L_{\alpha_1,\alpha_2}^\gamma(\bm{\mu},\Omega_t) \to -\infty$ as $t \to \infty$, and hence $L_{\alpha_1,\alpha_2}^\gamma$ does not attain its minimum over $\Theta$. 

\noindent\textbf{(2)}
We show that, for every $c \in \mathbb{R}$, the sublevel set of $L_{\alpha_1,\alpha_2}^\gamma(\cdot,\cdot)$ defined by
\[
    \mathcal{C}_c^{-}(L_{\alpha_1,\alpha_2}^\gamma(\cdot,\cdot))
    \coloneq
    \left\{
        (\bm{\mu},\Omega)\in\Theta:
        L_{\alpha_1,\alpha_2}^\gamma(\bm{\mu},\Omega)\le c
    \right\}
\]
is compact. 

First, for every $(\bm{\mu},\Omega) \in \Theta$,
\[
    L_{\alpha_1,\alpha_2}^\gamma(\bm{\mu},\Omega)
    \ge -\frac{1}{2(1+\gamma)}\log|\Omega|
    \to \infty \qquad (|\Omega|\downarrow 0 ) \text{. }
\]
Therefore, for any convergent sequence $\{(\bm{\mu}_\ell,\Omega_\ell)\}_{\ell \in \mathbb{N}}$ in $\mathcal{C}_c^{-}(L_{\alpha_1,\alpha_2}^\gamma(\cdot,\cdot))$ such that $(\bm{\mu}_\ell,\Omega_\ell) \to (\bm{\mu}^\dagger,\Omega^\dagger) \in \mathbb{R}^p \times \mathcal{S}^p$, we have $(\bm{\mu}^\dagger,\Omega^\dagger) \in \Theta$. 
Furthermore, the continuity of $L_{\alpha_1,\alpha_2}^\gamma(\cdot,\cdot)$ implies that $L_{\alpha_1,\alpha_2}^\gamma (\bm{\mu}^\dagger,\Omega^\dagger) \le c$. 
Thus, $\mathcal{C}_c^{-}(L_{\alpha_1,\alpha_2}^\gamma(\cdot,\cdot))$ is closed. 

Moreover, for every $(\bm{\mu},\Omega) \in \Theta$,
\[
    L_{\alpha_1,\alpha_2}^\gamma(\bm{\mu},\Omega)
    \ge -\frac{1}{2(1+\gamma)}\log|\Omega| +\frac{\alpha_2}{2}\operatorname{Tr}[\Omega]
    \to\infty \qquad(\operatorname{Tr}[\Omega]\to\infty) \text{. }
\]

Consequently, there exists $M_c\in(0,\infty)$ such that $\operatorname{Tr}[\Omega]\le M_c$ for every $(\bm{\mu},\Omega) \in \mathcal{C}_c^{-}(L_{\alpha_1,\alpha_2}^\gamma(\cdot,\cdot))$. 
Moreover, since
\[
    c \ge L_{\alpha_1,\alpha_2}^\gamma(\bm{\mu},\Omega)
    \ge -\frac{1}{2(1+\gamma)}\log|\Omega|
    \text{, }
\]
we have $|\Omega| \ge \exp(-2(1+\gamma)c)$. 
Thus,
\[
    \lambda_p(\Omega)
    \ge \frac{|\Omega|}{M_c^{p-1}}
    \ge \frac{\exp(-2(1+\gamma)c)}{M_c^{p-1}}
    \eqqcolon m_c>0
    \text{. }
\]
For every $i\in[n]$ and $(\bm{\mu},\Omega) \in \mathcal{C}_c^{-}(L_{\alpha_1,\alpha_2}^\gamma(\cdot,\cdot))$, we have
\[
    (\bm{x}_i-\bm{\mu})^\top \Omega(\bm{x}_i-\bm{\mu})
    \ge m_c\|\bm{x}_i-\bm{\mu}\|_2^2 \text{, }
\]
and hence
\[
    L_{\alpha_1, \alpha_2}^\gamma(\bm{\mu}, \Omega) \ge  -\frac{1}{\gamma} \log\left( \frac{1}{n}\sum_{i=1}^{n} \exp \left( -\frac{\gamma \, m_c}{2} \|\bm{x}_i - \bm{\mu}\|_2^2 \right) \right) - \frac{1}{2(1+\gamma)}\log|\Omega| \to \infty \quad (\|\bm{\mu}\|_2 \to \infty) \text{. }
\]

Therefore, $\mathcal{C}_c^{-} (L_{\alpha_1,\alpha_2}^\gamma(\cdot,\cdot))$ is compact. 
By continuity of $L_{\alpha_1,\alpha_2}^\gamma(\cdot,\cdot)$, a minimizer exists in $\Theta$. 
\end{proof}

\subsection{Proof of Lemma~\ref{lem:mukgam_bdcon}}
\begin{proof}[Proof of Lemma~\ref{lem:mukgam_bdcon}]
    \noindent\textbf{(1), (2)}
    The proofs of Lemma~\ref{lem:mukgam_bdcon}-(1) and (2) are analogous to those of Lemma~\ref{lem:mkgam_bdcon}-(1) and (2). 

    \noindent\textbf{(3)}
    We prove the contrapositive. 
    Suppose that $\{\|\hat{\bm{\mu}}(\mathrm{Z})\|_2: \mathrm{Z}\in\mathcal{E}_m(\mathrm{X})\}$ is unbounded. 
    
    Then, there exists a sequence $\{\mathrm{Z}_t\}_{t\in\mathbb{N}}
    \subset\mathcal{E}_m(\mathrm{X})$ such that, writing
    \[
        (\hat{\bm{\mu}}_t,\hat{\Omega}_t)
        \coloneqq
        (\hat{\bm{\mu}}(\mathrm{Z}_t),
        \hat{\Omega}(\mathrm{Z}_t))
        \text{, }
    \]
    we have $\|\hat{\bm{\mu}}_t\|_2\to\infty$ as $t\to\infty$. 
    For each $t\in\mathbb{N}$, write
    \[
        \mathrm{Z}_t
        =(\bm{x}_1,\ldots,\bm{x}_n, \bm{y}_{t,1},\ldots,\bm{y}_{t,m})
        =(\bm{z}_{t,1},\ldots,\bm{z}_{t,N}) \text{. }
    \]
    Since $\|\bm{x}_i\|_2<\infty$ for every $i\in[n]$, $\|\bm{x}_i-\hat{\bm{\mu}}_t\|_2 \to \infty$ as $t \to \infty$. 
    Furthermore, by Lemma~\ref{lem:mukgam_bdcon}-(2), there exists $c\in(0,\infty)$ such that $\hat{\Omega}_t\succeq cI_p$ for all $t\in\mathbb{N}$. 
    Consequently,
    \[
        (\bm{x}_i-\hat{\bm{\mu}}_t)^\top \hat{\Omega}_t (\bm{x}_i-\hat{\bm{\mu}}_t)
        \ge c\|\bm{x}_i-\hat{\bm{\mu}}_t\|_2^2
        \to\infty \qquad(t\to\infty) \text{, }
    \]
    which implies that
    \[
        \sum_{i=1}^n \exp\left( -\frac{\gamma}{2} (\bm{x}_i-\hat{\bm{\mu}}_t)^\top \hat{\Omega}_t (\bm{x}_i-\hat{\bm{\mu}}_t) \right)
        \to 0 \qquad(t\to\infty) \text{. }
    \]
    Moreover, for $\mathrm{Y}_t = (\bm{y}_{t,1},\ldots,\bm{y}_{t,m})$, we have
    \[
        \sum_{i=1}^m \exp\left( -\frac{\gamma}{2} (\bm{y}_{t,i} - \hat{\bm{\mu}}_t)^\top \hat{\Omega}_t (\bm{y}_{t,i} -\hat{\bm{\mu}}_t) \right) \le m \text{. }
    \]
    Therefore,
    \begin{equation}\label{eq:l1}
        \liminf_{t\to\infty} L_{\alpha_1,\alpha_2}^{\gamma}  (\hat{\bm{\mu}}_t,\hat{\Omega}_t;\mathrm Z_t) \ge -\frac{1}{\gamma}\log\frac{m}{N}+v \text{. }
    \end{equation}

    Next, by the definition of $v_\mathrm{X}$, for every $\delta\in(0,\infty)$, there exists $(\bm{\mu}_\delta,\Omega_\delta)\in\Theta$ such that
    \begin{equation}\label{eq:l2}
        L_{\alpha_1,\alpha_2}^{\gamma} (\bm{\mu}_\delta,\Omega_\delta;\mathrm{X}) \le v_\mathrm{X} + \delta \text{. }
    \end{equation}
    For this fixed $(\bm{\mu}_\delta,\Omega_\delta)$, we have
    \[
        \frac{1}{N} \sum_{i=1}^N \exp\left( -\frac{\gamma}{2} (\bm{z}_{t,i} - \bm{\mu}_{\delta})^\top \Omega_{\delta} (\bm{z}_{t,i} -\bm{\mu}_{\delta}) \right) 
        \ge \frac{n}{N} \cdot \frac{1}{n} \sum_{i=1}^n \exp\left(
        -\frac{\gamma}{2} (\bm x_i-\bm{\mu}_{\delta})^\top \Omega_{\delta} (\bm x_i-\bm{\mu}_{\delta}) \right) \text{. }
    \]
    Combining this inequality with \eqref{eq:l2} yields
    \[
        L_{\alpha_1,\alpha_2}^{\gamma} (\bm{\mu}_{\delta},\Omega_{\delta};\mathrm Z_t) \le L_{\alpha_1,\alpha_2}^{\gamma} (\bm{\mu}_{\delta},\Omega_{\delta};\mathrm{X}) + \frac{1}{\gamma}\log\frac{N}{n} \le v_\mathrm{X} + \frac{1}{\gamma}\log\frac{N}{n} + \delta \text{. }
    \]
    Since $(\hat{\bm{\mu}}_t,\hat{\Omega}_t)$ is a global minimizer of
    $L_{\alpha_1,\alpha_2}^{\gamma}(\cdot,\cdot;\mathrm{Z}_t)$, we have
    \[
        L_{\alpha_1,\alpha_2}^{\gamma} (\hat{\bm{\mu}}_t,\hat{\Omega}_t;\mathrm Z_t)
        \le v_\mathrm{X} + \frac{1}{\gamma}\log\frac{N}{n} + \delta \text{. }
    \]
    Since $\delta>0$ is arbitrary, we obtain
    \begin{equation}\label{eq:l3}
    \limsup_{t\to\infty} L_{\alpha_1,\alpha_2}^{\gamma} (\hat{\bm{\mu}}_t,\hat{\Omega}_t;\mathrm Z_t) \le v_\mathrm{X} + \frac{1}{\gamma}\log\frac{N}{n} \text{. }
    \end{equation}
    
    Combining \eqref{eq:l1} and \eqref{eq:l3} yields
    \[
        \begin{aligned}
            -\frac{1}{\gamma}\log\frac{m}{N}+v \le v_\mathrm{X} + \frac{1}{\gamma}\log\frac{N}{n} 
            \iff& \log\frac{m}{N} + \log\frac{N}{n} \ge -\gamma \left(v_\mathrm{X} - v \right) \\
            \iff& m \ge A_\mathrm{X} \text{. }
        \end{aligned}
    \]

    \noindent\textbf{(4)}
    We prove the contrapositive. 
    Suppose that $\{\|\hat{\bm{\mu}}(\mathrm{Z})\|_2: \mathrm{Z}\in\mathcal{E}_m(\mathrm{X})\}$ is bounded. 
    
    Consider a sequence $\{\bm{y}_t\}_{t\in\mathbb{N}}\subset\mathbb{R}^p$ such that $\|\bm{y}_t\|_2\to\infty$ as $t\to\infty$. 
    For each $t \in \mathbb{N}$, define $\mathrm{Y}_t \coloneqq (\bm{y}_t,\ldots,\bm{y}_t)$ to consist of $m$ identical observations, and let $\mathrm{Z}_t \coloneqq (\bm{x}_1,\ldots,\bm{x}_n, \bm{y}_t,\ldots,\bm{y}_t) = (\bm{z}_{t,1},\ldots,\bm{z}_{t,N})$. 
    Write $(\hat{\bm{\mu}}_t,\hat{\Omega}_t) \coloneq (\hat{\bm{\mu}}(\mathrm Z_t),\hat{\Omega}(\mathrm Z_t))$. 
    By assumption, there exists $M \in (0,\infty)$ such that $\|\hat{\bm{\mu}}_t\|_2\le M$ for all $t \in \mathbb{N}$. 
    Furthermore, by Lemma~\ref{lem:mukgam_bdcon}-(1) and (2), there exist constants $c \in (0,\infty)$ and $C \in (c,\infty)$ such that $c I_p \preceq \hat{\Omega}_t \preceq CI_p$ for all $t\in\mathbb{N}$. 
    Consequently,
    \[
        m \exp\left( -\frac{\gamma}{2} (\bm{y}_t-\hat{\bm{\mu}}_t)^\top
        \hat{\Omega}_t (\bm{y}_t-\hat{\bm{\mu}}_t) \right) \le m \exp\left( -\frac{c \, \gamma}{2} \|\bm y_t-\hat{\bm{\mu}}_t\|_2^2 \right) \to 0 \quad (t\to\infty) \text{. }
    \]

    On the other hand, since $\mathrm{X}$ is fixed and $\{(\hat{\bm{\mu}}_t,\hat{\Omega}_t)\}_{t\in\mathbb{N}}$ is bounded, we have
    \[
        \inf_{t\in\mathbb{N}} \sum_{i=1}^n \exp\left( -\frac{\gamma}{2} (\bm{x}_i- \hat{\bm{\mu}}_t)^\top \hat{\Omega}_t (\bm{x}_i-\hat{\bm{\mu}}_t) \right) > 0 \text{. }
    \]
    Thus, noting that
    \[
    \begin{aligned}
        &-\frac{1}{\gamma} \log\left( \frac{1}{N} \sum_{i=1}^n
        \exp\left( -\frac{\gamma}{2} (\bm{x}_i-\hat{\bm{\mu}}_t)^\top \hat{\Omega}_t (\bm{x}_i - \hat{\bm{\mu}}_t) \right) + o(1) \right) \\
        &= -\frac{1}{\gamma} \log\left( \frac{1}{N} \sum_{i=1}^n
        \exp\left( -\frac{\gamma}{2} (\bm{x}_i-\hat{\bm{\mu}}_t)^\top \hat{\Omega}_t (\bm{x}_i - \hat{\bm{\mu}}_t) \right) \right) + o(1)
    \end{aligned}
    \]
    we obtain
    \[
        L_{\alpha_1,\alpha_2}^{\gamma} (\hat{\bm{\mu}}_t,\hat{\Omega}_t;\mathrm Z_t) 
        = L_{\alpha_1,\alpha_2}^{\gamma} (\hat{\bm{\mu}}_t,\hat{\Omega}_t;\mathrm{X}) + \frac{1}{\gamma}\log\frac{N}{n} + o(1) \text{. }
    \]
    Therefore, 
    \begin{equation}\label{eq:l4}
        \liminf_{t\to\infty} L_{\alpha_1,\alpha_2}^{\gamma} (\hat{\bm{\mu}}_t,\hat{\Omega}_t;\mathrm Z_t) \ge v_\mathrm{X} + \frac{1}{\gamma}\log\frac{N}{n} \text{. }
    \end{equation}

    Next, by the definition of $v$, for every $\delta \in (0,\infty)$, there exists $\Omega_\delta \in \mathcal{S}_{++}^p$ such that
    \begin{equation}\label{eq:l5}
        -\frac{1}{2(1+\gamma)}\log|\Omega_\delta| + \frac{\alpha_1}{2} \|\Omega_\delta-\operatorname{diag}(\Omega_\delta)\|_1 + \frac{\alpha_2}{2}\operatorname{Tr}[\Omega_\delta] \le v + \delta \text{. }
    \end{equation}
    Since $\mathrm{Y}_t$ consists of $m$ identical observations, we have
    \[
        m \exp\left( -\frac{\gamma}{2} (\bm{y}_t-\bm{y}_t)^\top \Omega_\delta (\bm{y}_t-\bm{y}_t) \right) = m \text{. }
    \]
    Combining this equality with \eqref{eq:l5} yields
    \[
    \begin{aligned}
        L_{\alpha_1,\alpha_2}^{\gamma} (\bm{y}_t,\Omega_\delta;\mathrm Z_t) 
        &\le -\frac{1}{\gamma}\log\frac{m}{N} -\frac{1}{2(1+\gamma)}\log|\Omega_\delta| + \frac{\alpha_1}{2} \|\Omega_\delta-\operatorname{diag}(\Omega_\delta)\|_1 + \frac{\alpha_2}{2}\operatorname{Tr}[\Omega_\delta]  \\
        &\le -\frac{1}{\gamma}\log\frac{m}{N} + v+\delta
    \end{aligned}
    \]
    Since $(\hat{\bm{\mu}}_t,\hat{\Omega}_t)$ is a global minimizer of $L_{\alpha_1,\alpha_2}^{\gamma} (\cdot,\cdot;\mathrm{Z}_t)$, we have
    \[
        L_{\alpha_1,\alpha_2}^{\gamma} (\hat{\bm{\mu}}_t,\hat{\Omega}_t;\mathrm Z_t) \le -\frac{1}{\gamma}\log\frac{m}{N} + v + \delta \text{. }
    \]
    Since $\delta>0$ is arbitrary, we obtain
    \begin{equation}\label{eq:l6}
        \limsup_{t\to\infty} L_{\alpha_1,\alpha_2}^{\gamma} (\hat{\bm{\mu}}_t,\hat{\Omega}_t;\mathrm Z_t) \le -\frac{1}{\gamma}\log\frac{m}{N} + v \text{. }
    \end{equation}

    Combining \eqref{eq:l4} and \eqref{eq:l6} yields
    \[
        v_\mathrm{X} + \frac{1}{\gamma}\log\frac{N}{n} \le -\frac{1}{\gamma}\log\frac{m}{N} + v \iff m \le A_\mathrm{X}\text{. }
    \]
\end{proof}

\subsection{Proof of Theorem~\ref{thm:mukgam_bdp}}
\begin{proof}[Proof of Theorem~\ref{thm:mukgam_bdp}]
    The result follows immediately from Theorem~\ref{thm:mukgam_excon} and Lemma~\ref{lem:mukgam_bdcon}. 
\end{proof}

\subsection{Proof of Proposition~\ref{prop:eva_ub}}
\begin{proof}[Proof of Proposition~\ref{prop:eva_ub}]
    By the definition of $A_\mathrm{X}$, we have
    \[
    \begin{aligned}
        A_\mathrm{X} &= \max_{(\bm{\mu}, \Omega) \in \Theta} \left\{ \sum_{i=1}^n \exp\left( -\gamma \left\{ \frac{1}{2} (\bm{x}_i-\bm{\mu})^\top \Omega (\bm{x}_i - \bm{\mu}) -\frac{1}{2(1+\gamma)}\log|\Omega| + \frac{\alpha_1}{2} \|\Omega-\operatorname{diag}(\Omega)\|_1 + \frac{\alpha_2}{2}\operatorname{Tr}[\Omega] - v \right\} \right) \right\}\\
        &\le \max_{\bm{\mu} \in \mathbb{R}^p} \left\{ \sum_{i=1}^n \exp\left( -\gamma \left( \min_{\Omega \in \mathcal{S}_{++}^p} \left\{ \frac{1}{2} (\bm{x}_i - \bm{\mu})^\top \Omega (\bm{x}_i - \bm{\mu}) -\frac{1}{2(1+\gamma)}\log|\Omega| + \frac{\alpha_2}{2}\operatorname{Tr}[\Omega] \right\} - v \right) \right) \right\} \text{. }
    \end{aligned}
    \]
    
    Here,
    \[ 
        v = \frac{p}{2(1+\gamma)} \left\{ 1+\log((1+\gamma)\alpha_2) \right\}
    \]
    and
    \[ 
        \min_{\Omega \in \mathcal{S}_{++}^p} \left\{ \frac{1}{2} (\bm{x}_i - \bm{\mu})^\top \Omega (\bm{x}_i - \bm{\mu}) -\frac{1}{2(1+\gamma)}\log|\Omega| + \frac{\alpha_2}{2}\operatorname{Tr}[\Omega] \right\} 
        = v+ \frac{1}{2(1+\gamma)} \log\left( 1+\frac{\|\bm{x}_i-\bm{\mu}\|_2^2}{\alpha_2} \right) \text{. }
    \]
    Therefore,
    \[
        A_\mathrm{X} 
        \le \sup_{\bm{\mu} \in \mathbb{R}^p} \left\{ \sum_{i=1}^n
        \left( 1+\frac{\|\bm{x}_i - \bm{\mu}\|_2^2}{\alpha_2}
        \right)^{-\frac{\gamma}{2(1+\gamma)}} \right\} \text{. }
    \]

    For any $\bm{\mu}\in\mathbb{R}^p$, there is at most one index $i\in[n]$ satisfying $\|\bm{x}_i - \bm{\mu}\|_2 < \Delta_\mathrm{X} / 2$. 
    Consequently, for every $\bm{\mu}\in\mathbb{R}^p$,
    \[
        \sum_{i=1}^n \left( 1+\frac{\|\bm{x}_i - \bm{\mu}\|_2^2}{\alpha_2} \right)^{-\frac{\gamma}{2(1+\gamma)}} 
        \le 1+(n-1) \left( 1+\frac{\Delta_\mathrm{X}^2}{4\alpha_2} \right)^{-\frac{\gamma}{2(1+\gamma)}} \text{. }
    \]
\end{proof}

\section{Concluding remarks}\label{sec:sum}
\begin{table}[t]
  \centering

  \caption{Summary of the results on the existence of a minimizer and the AdBP. 
  For $A_\mathrm{X} \in \mathbb{N}$, see Lemma~\ref{lem:mukgam_bdcon}. }\label{tab:theory_summary}
  \renewcommand{\arraystretch}{1.15}
  \newcommand{\tabmethod}[2]{{\renewcommand{\arraystretch}{0.8}%
    \begin{tabular}[c]{@{}l@{}}
      #1\\ {\footnotesize #2}
    \end{tabular}}}
  \begin{tabular}{llll}
    \toprule
    Mean & Method & Existence of a minimizer & AdBP \\
    \midrule
    Known
      & \tabmethod{Unpenalized $\gamma$-estimator}
        {$(\alpha_1 = 0,\ \alpha_2 = 0)$}
      & No minimizer
      & --- \\
    \addlinespace[5pt]
      & \tabmethod{$\gamma$-lasso}
        {$(\alpha_1 > 0,\ \alpha_2 = 0)$}
      & Exists iff $x_{ij} \neq 0$ for all $i, j$
      & $1/(n+1)$ \\
    \addlinespace[5pt]
      & \tabmethod{Proposed method}
        {$(\alpha_1 \ge 0,\ \alpha_2 > 0)$}
      & Always exists
      & $1$ \\
    \midrule
    Unknown
      & \tabmethod{$\gamma$-lasso}
        {$(\alpha_1 \ge 0,\ \alpha_2 = 0)$}
      & No minimizer
      & --- \\
    \addlinespace[5pt]
      & \tabmethod{Proposed method}
        {$(\alpha_1 \ge 0,\ \alpha_2 > 0)$}
      & Always exists
      & \tabmethod
        {$\lceil A_\mathrm{X} \rceil / (n + \lceil A_\mathrm{X} \rceil)$}
        {$(A_\mathrm{X} \notin \mathbb{N})$} \\
    \bottomrule
  \end{tabular}
\end{table}

We proposed an $M$-estimator by adding a penalty term that induces LW-type shrinkage to the objective function of the $\gamma$-lasso, a sparse precision matrix estimation method based on the minimization of the $\gamma$-divergence. 
We established conditions for the existence of the $\gamma$-lasso and the proposed estimator in both the known-mean and unknown-mean cases.
We determined the AdBP of the $\gamma$-lasso when the mean is known and evaluated the AdBP of the proposed estimator in both cases. 
These theoretical results are summarized in Table~\ref{tab:theory_summary}. 

In particular, despite possessing the redescending property, the $\gamma$-lasso has an AdBP of $1/(n+1)$ when the mean is known, providing a concrete example of how the redescending property and the AdBP capture different aspects of estimator robustness. 
The proposed estimator has an AdBP of $1$ when the mean is known. 
When the mean is unknown, the AdBP of the proposed estimator depends on the configuration of the data points. 
In this case, any breakdown of the joint estimator is attributable 
solely to that of the mean vector estimator. 

In the numerical experiments, we observed that even when the $\gamma$-lasso has no global minimizer, the sequences generated by the MM algorithm converged numerically to stationary points without exhibiting pathological behavior. 
Under both the Huber contamination model and multivariate $t$-distributions, the proposed penalty term tended to improve the accuracy of precision structure estimation. 
In the latter setting, it also tended to improve the accuracy of graph structure estimation. 

The present study focused on the theoretical properties of the $\gamma$-lasso and the proposed estimator defined as global minimizers. 
The numerical results nevertheless suggest that using a stationary point obtained by the MM algorithm as an estimate can also be useful in practice. 
A direction for future research is to establish conditions for the existence of stationary points and to derive theoretical results on the associated estimation errors. 

\section*{Acknowledgment}
We thank Professor Koji Tsukuda for his careful reading and valuable comments. 

\section*{Funding}
This research did not receive any specific grant from funding agencies in the public, commercial, or not-for-profit sectors. 

\section*{Declaration of AI Use}
During the preparation of this manuscript, the authors used ChatGPT (OpenAI) for English translation, editing, and brainstorming proof strategies, and Claude (Anthropic) for assistance with coding the numerical experiments. 
The authors independently verified all mathematical arguments and take full responsibility for the content of this manuscript. 

\startappendix

\section[Selection of alpha~1 and initialization of the MM algorithm]{Selection of $\alpha_1$ and initialization of the MM algorithm}
Following the approach in Appendix~C of \cite{HFS17}, we select $\alpha_1$ as follows. 

\begin{enumerate}
    \item
    We first set $\alpha_2=0$ and apply the MM algorithm to the constrained minimization problem 
    \[
        \inf_{\substack{(\bm{\mu},\Omega)\in\Theta\\ \Omega_{jk}=0\ (j\neq k)}} L_{\alpha_1,0}^{\gamma}(\bm{\mu},\Omega) \text{, }
    \]
    starting with equal weights $w_i^{(0)}=1/n$ for all $i\in[n]$. 
    Let $(\widetilde{\bm{\mu}},\widetilde{\Omega})$ denote heuristic estimate. 
    Define
    \[
        \widetilde{w}_i
        \coloneq
        w_i(\widetilde{\bm{\mu}},\widetilde{\Omega}),
        \qquad
        \widetilde{S}_w
        \coloneq
        \sum_{i=1}^n \widetilde{w}_i
        (\bm{x}_i-\widetilde{\bm{\mu}})
        (\bm{x}_i-\widetilde{\bm{\mu}})^\top \text{. }
    \]
    If $(\widetilde{\bm{\mu}},\widetilde{\Omega})$ is a fixed point of the constrained MM updates, then $\alpha_{1,\max} \coloneq \max_{j\neq k}
    |(\widetilde{S}_w)_{jk}|$ is the smallest value of $\alpha_1$ for which an unconstrained MM update starting from $(\widetilde{\bm{\mu}},\widetilde{\Omega})$ keeps $\Omega$ diagonal. 

    \item
    We take 20 logarithmically spaced values of $\alpha_1$ given by
    \[
        \alpha_1^{(\ell)} \coloneq \alpha_{1,\max}\,0.2^{\,(\ell-1)/19},
        \qquad \ell\in[20].
    \]
\end{enumerate}

For each $\alpha_1^{(\ell)}$, we apply the MM algorithm in increasing order of $\alpha_2$, starting from $(\widetilde{\bm{\mu}},\widetilde{\Omega})$ and using warm starts for subsequent values of $\alpha_2$. 
When the mean is known, we carry out the same procedure with $\bm{\mu}$ fixed at $\bm{0}$ throughout the MM iterations. 

\section{Generation of the true precision matrix}
We generate a random sparse precision matrix $\Omega \in \mathcal{S}_{++}^p$ following \cite{HFS17, TLMLFW14}. 

\begin{enumerate} 
    \item 
    Fix $p \in \mathbb{N}$.
    
    \item 
    Generate a matrix $E \in \mathbb{R}^{p\times p}$ whose entries
    $E_{jk}$ are independently drawn from the uniform distribution
    on $[-0.75,-0.25]\cup[0.25,0.75]$. 
    
    \item 
    Generate mutually independent random variables
    $\{B_{jk}\}_{1\le j<k\le p}$, each taking the value $0$
    with probability $\rho \in (0,1)$ and $1$ with probability $1-\rho$.
    For each $1\le j<k\le p$, set
    \[
        F_{jk}=B_{jk}E_{jk}, \qquad F_{kj}=B_{jk}E_{kj},
    \]
    and set $F_{jj}=E_{jj}$ for each $j\in[p]$. 
    
    \item 
    Construct a symmetric matrix $G=(F+F^\top)/2 \in \mathcal{S}^p$ and set
    \[
        \widetilde{G}
        = G+\bigl(\lambda_\mathrm{min}-\lambda_p(G)\bigr)I_p
        \in \mathcal{S}_{++}^p,
    \]
    where $\lambda_\mathrm{min}>0$, so that $\lambda_p(\widetilde{G})=\lambda_\mathrm{min}$. 

    \item
    Set
    \[
        L=\operatorname{diag}
        \left(
            \left(
                \sqrt{\left(\widetilde{G}^{-1}\right)_{11}},
                \ldots,
                \sqrt{\left(\widetilde{G}^{-1}\right)_{pp}}
            \right)^\top
        \right)
    \]
    and define the precision matrix by
    \[
        \Omega=L\widetilde{G}L \in \mathcal{S}_{++}^p.
    \]
    This scaling ensures that all diagonal entries of the covariance
    matrix $\Sigma=\Omega^{-1}$ are equal to $1$.
    Standardizing the marginal variances of the population to unity
    mitigates the effect of differences in scale across variables
    on the estimation results. 
\end{enumerate} 

Since the entries of $E$ are drawn from a continuous distribution, the probability that nonzero entries cancel each other out during the symmetrization in Step~4 is zero.
Consequently, the zero--nonzero pattern of the off-diagonal entries
of $\Omega$ coincides almost surely with that of $F$ constructed
in Step~3. 
The parameter $\rho$ represents the probability that each off-diagonal entry is zero and thus controls the sparsity of $\Omega$. 
In the numerical experiments, we set $\rho = 0.95$ and $\lambda_\mathrm{min} = 0.1$.

\end{document}